# Multimodal Learning Analytics in Open-Ended Learning Environments

**Gautam Biswas[1], Joyce H. Fonteles[1], Clayton Cohn[1], and T.S. Ashwin[1]**

[1]Department of Computer Science, Vanderbilt University, 1025 16th Ave South, Nashville, TN 37212. USA.

## ABSTRACT

This chapter provides an overview of Multimodal Learning Analytics (MMLA) and introduces a Human-AI framework for implementing MMLA in K–12 open-ended learning environments. In these contexts, learning encompasses conversation, gestures, emotional expressions, and rich interactions that extend beyond clickstream data collected from computer-based learning environments. We outline a comprehensive data collection and analysis pipeline that ensures aligned data capture. This pipeline incorporates a Human-AI approach to define relevant educational constructs, which guides modality-specific modeling, fusion, and validation using AI algorithms. We illustrate this framework through ecologically valid classroom studies. Our MMLA pipeline, SyncFlow, enables scalable, time-aligned collection and online processing of heterogeneous data streams. A theory-driven late-fusion pipeline utilizes expert codebooks and support from Large Language Models (LLMs) to infer self-regulated learning and socially shared regulation of learning behaviors. This process enables scalable verification via an LLM-as-Judge approach. Using MMLA streams, we demonstrate theory- and evidence-driven adaptive support using the Copa conversational agent in a collaborative computational modeling environment. Additionally, we model dyadic emotion regulation to capture the socio-affective dynamics of collaboration.

## 1 INTRODUCTION

Multimodal learning analytics (MMLA) refers to the measurement, integration, and interpretation of multiple, time-aligned data streams, such as audio, video, eye gaze, gesture, writing traces, and sensor data, collected in classroom environments to better understand learning as it unfolds [17, 99]. This approach is especially consequential in open-ended learning environments, where students engage in inquiry, design, modeling, and collaborative problem-solving that are difficult to capture with traditional learning analytics methods, which primarily analyze and draw inferences from clickstream and system log data collected from the computer-based learning environment alone [75, 78]. MMLA expands on this by integrating diverse physical, behavioral, and physiological signals. By bringing together complementary signals, MMLA can reveal not only what learners produce but also how they reason, coordinate, persist, and build understanding over time, as well as where they succeed and where they face difficulties, thus offering a richer view of engagement, collab-oration quality, and higher-order thinking as students work on their learning tasks [29, 52, 53, 140].

Historically, AI-based learning analytics began with log-based traces from learning management systems and intelligent tutoring systems: clicks, problem attempts, and time-on-task—often supplemented by observation notes or small-scale qualitative coding to interpret what the logs could not capture [4, 55, 67, 74, 76, 120]. As learning research and practice increasingly emphasized collaboration, inquiry, making, and even embodied learning, it became clear that many consequential aspects of learning were occurring *off-platform*, distributed across talk, gesture, posture, gaze, and interactions with shared physical artifacts [53]. In response, instrumentation expanded beyond digital logs to include synchronized recordings of discourse and embodied interaction, enabling researchers to study learning as a situated, social process rather than a sequence of isolated screen events [35, 46, 97, 117].

Artificial intelligence is the central enabling technology for multimodal learning analytics, processing, integrating, and interpreting heterogeneous data streams such as text, video, audio, and sensor signals [35, 95]. It automates feature extraction, identifies latent behavioral patterns, and supports real-time insights to personalize instruction [71]. Through data fusion and machine-learning-based pattern recognition, AI can infer learner states (e.g., engagement, confusion, or cognitive load) and deliver immediate feedback to enable timely instructional adjustments, automated reporting, classroom monitoring, and adaptive learning task selection [107, 122]. Several recent papers review the use of AI and machine learning methods in multimodal analytics (e.g., [68, 97, 109, 128]) for education and training applications. We refer readers to these references and instead focus on using MMLA in ecologically relevant situations, e.g., real classroom deployments, to support both students and their teachers. As a result, our focus is on Human-AI approaches for effective MMLA in educational settings and on developing and deploying infrastructure in the form of computational pipelines and conversational agent frameworks that support theory-driven analyses of complex, high-volume multimodal (video, speech, and logs) data to generate actionable information in classroom environments.

MMLA is increasingly an essential component of AI in Education (AIED), a field that develops and applies artificial intelligence to support and improve teaching, learning, and educational decision-making through tools such as adaptive instruction, automated feedback, and learning analytics [134]. MMLA, supported by AI technologies, is used in K–12 and higher education to analyze learning performance and behaviors, including participation, discourse, collaboration, learning progression, and regulation, by combining audio, video, physiological sensor streams, and log-based interaction traces. Such analyses can surface participation patterns, discussion quality, and inquiry processes that support learning and understanding in classrooms, labs, and maker spaces, providing insights often overlooked by traditional analytics [22, 34, 79, 117, 142]. In professional training, multimodal analytics is common in simulation-based AR/VR and mixed-reality environments, where skill development involves cognitive, psychomotor, and decision-making components, and performance improvement is often the primary objective [29, 44, 109, 135]. In high-stakes medical and emergency-response contexts, such as clinical and surgical training, these approaches focus on precise skill acquisition, rapid decision-making, and effective teamwork [18, 73, 98, 114]. Advances in technology have extended multimodal skill and performance analysis to aviation, military, industrial, and vocational training, leveraging combinations of tool and motion traces, speech and team communication patterns, gaze/attention measures, and physiological signals to assess proficiency, workload, procedural adherence, and team coordination, and to enable feedback and adaptive coaching [21, 38, 83, 136, 141].

In informal and semi-structured learning spaces, multimodal approaches facilitate the analysis of exploration, collaboration, and learning-by-doing. This includes maker spaces, workshops, and project-based studios, where tool use and peer interaction are tracked alongside digital traces [61]. Additionally, museums and informal settings study visitor movements and interactions to gauge engagement, while workplace learning contexts link feedback and collaboration to learning opportunities [42, 122].

Today, many open-ended STEM learning environments are rich in sensors and modalities, incorporating classroom video, audio, speech recognition, gesture tracking, and more. These data streams are analyzed using deep learning and language models (LLMs) to identify interaction patterns and enhance robustness in noisy environments [46, 68, 128]. This enhances insight into engagement, collaboration quality, and conceptual progress, enabling applications such as real-time teacher dashboards and LLM-based conversational support for students.

However, MMLA is complex because it aims to understand learning by integrating diverse, high-frequency data streams (video, audio, click logs, and physiological signals) that vary over time and context. Mapping these signals to concepts like learning behavior constructs, engagement, and skill acquisition is challenging due to ambiguities, misalignments, missing data, and ethical concerns. Purely automated methods driven by deep learning AI algorithms can be unreliable, as AI can misinterpret patterns and overlook contextual nuances [116]. A *human–AI approach* combines the computational strengths of AI with human judgment, guided by theoretical frameworks to ensure that MMLA outputs are both predictive and educationally valid for real learning environments [34]. More specifically, a human–AI framework for MMLA integrates multimodal data analysis with oversight from researchers, educators, and learners to co-interpret evidence, provide transparent, privacy-aware insights, and enable human-controlled interventions that improve overall understanding of learning processes and, ultimately, learning outcomes. Additionally, training AI algorithms in this space requires substantial amounts of high-quality data, which is costly and error-prone to produce. Systematic human validation (e.g., expert review, adjudication, and iterative refinement) can improve label quality and, in turn, model training and prediction accuracy over iterative cycles of training and testing.

This chapter examines multimodal learning analytics (MMLA) in K–12 open-ended learning environments (OELEs). Prior work has described design processes that support constructivist and active learning and scaffold learners in these environments [16, 62, 63, 75, 146]. OELEs encompass a broad range of computer-based, mixed-reality, and virtual reality contexts, including constructivist learning environments that support inquiry, model building, and problem solving (e.g., [66, 78, 80]), robotics labs and makerspaces [108, 147], and other project-based activities that integrate computer-based environments with enactment in physical spaces [36, 46, 72]. MMLA leverages multiple modalities to track learner behaviors and performance as students engage in digital, physical, and collaborative activities within noisy and sometimes chaotic classroom settings. Although we address MMLA in OELEs, we do not discuss these environments in depth to maintain focus on multimodal analytics.

We define MMLA as the measurement, integration, and interpretation of multiple time-aligned data streams using AI algorithms to characterize learning as it unfolds when students work in OELEs in classrooms, where critical evidence of learning performance and behaviors is often off-platform (e.g., speech, gaze, and gesture) and cannot be captured by clickstream data alone. We propose a theory-aligned human–AI framework that structures MMLA as an iterative pipeline encompassing synchronized data capture, stakeholder-informed construct and codebook development, modality-specific modeling, multimodal fusion, and validation.

To support scalable classroom deployment, we introduce SyncFlow, a cloud-first, session-based infrastructure that aligns heterogeneous streams on a shared timeline, and we develop computational pipelines for processing audio, video, and log data, enabled by state-of-the-art representation learning algorithms. We further present theory-driven late fusion and LLM-supported workflows for codebook-based classification, explanation, and scalable verification via an LLM-as-Judge process that complements human review. Studies reported in this chapter explore the development of analytical measures that enhance our understanding of student learning and performance. As demonstrations, our analyses target SRL/SSRL and dyadic emotion regulation and culminate in evidence-traceable interventions using a collaborative peer agent (Copa) within an Evidence–Decision–Feedback framework.

Overall, this chapter uses the MMLA framing discussed above to address the challenges encountered in real-world classroom deployments, and the approaches we have developed to address them. Section 2 summarizes prior reviews of MMLA and presents a framework for its applications in K-12 settings. Section 3 outlines our generic framework for a Human-AI approach to MMLA and reviews the stages of MMLA data collection, analysis, and the derivation of actionable information to support instruction and learning. Next, Section 4 discusses various classroom studies that use multimodal pipelines to collect, preprocess, and analyze aligned multimodal data. Recently, we have used the results of our MMLA analyses to inform conversational agents that serve as peers to support student learning. We conclude this section by highlighting our contributions to advancing the state of the art in MMLA in authentic K-12 classroom environments. Section 5 highlights the ongoing challenges in developing and scaling MMLA in authentic learning environments. It also discusses how our work, detailed in Section 4, addresses key obstacles in MMLA analysis. This section concludes with a brief overview of the outstanding challenges that must be addressed to enhance MMLA's impact and benefits for all users.

## 2 FRAMING THE PROBLEM

Recent publications in MMLA reveal that it centers on a few key themes, particularly concerning *its purpose and what it can validly measure* [101]. These papers present MMLA as a tool for examining learners’ cognitive, emotional, and social processes with greater temporal precision and ecological validity than traditional log-data analytics. However, these papers also highlight inconsistency in the field's application of theoretical frameworks [52]. For instance, learning theory is often used to justify certain constructs or guide research design, rather than to support deeper explanatory analyses or enhance theories of student learning [52]. When theory is applied, it predominantly focuses on the cognitive domain and the intersections between cognitive and affective aspects, whereas fewer theory-driven studies examine the social dimensions of learning [35, 100].

A second theme is the emergence of *process frameworks and taxonomies* that decompose MMLA into stages: data capture → processing/fusion → modeling → feedback/action [39, 94, 100]. Reviews and taxonomies highlight common modalities, such as digital traces, audio/video, location/proxemics, physiological signals, psychometrics, and environmental data, and common targets/indicators, such as engagement, emotion, collaboration, cognitive load, task performance, and learning outcomes [97]. This framing also foregrounds methodological challenges, especially *data fusion*, i.e., how to combine streams meaningfully [54, 86]; *construct validity*, i.e., whether we are measuring what we claim [86, 122]; and *interpretability*, e.g., how to translate models into evidence that teachers can use [58, 85, 123]. Across the documents, state-of-the-art is described as technically capable of producing rich models and visualizations, yet still developing shared standards for aligning modalities, constructs, and pedagogy in a replicable way [97]. These methodological challenges suggest that neither purely expert-driven analyses nor fully automated AI approaches alone are sufficient for robust MMLA, motivating frameworks that integrate educational expertise with scalable AI methods across the analytics pipeline.

Third, a central yet underexplored theme that requires further investigation for accurately detecting, labeling, and validating learning behaviors from multimodal data is the systematic development of methods for *Human–AI collaboration* [49]. Collecting, synchronizing, cleaning, and interpreting multimodal data is complex, and AI algorithms can overlook domain-specific interpretations, emotional nuances, and subtleties in social interactions, particularly when training data is limited and incomplete. Human–AI collaboration is driven by the complementary strengths and limitations of human expertise and AI methods. Human experts contribute educational theory, construct definition, contextual interpretation, and validation, but manual analysis does not scale to the volume and complexity of multimodal classroom data. AI methods can process heterogeneous multimodal streams and identify behavioral patterns at scale, but may overlook pedagogical context, construct validity, and subtle social interactions. Consequently, effective MMLA increasingly depends on workflows in which human expertise guides AI development and AI supports scalable multimodal analysis. Cohn et al. [34] showcase a Human-AI approach by developing an AI-generated multimodal timeline for the collaborative STEM learning environment (C2STEM) [66]. This involved integrating logs, videos, audio, emotional data, discourse summaries, and collaboration metrics onto an AI-generated timeline. Researchers and a teacher reviewed selected segments on the timeline and validated AI-generated transcripts and emotion labels for these segments. The researchers then used the AI-generated timeline to identify student challenges and strategies, informing further training of AI algorithms for better difficulty thresholds and intervention timing. Significant gaps in student activity were noted, and the summaries helped refine the difficulty-detection system for continuous improvement.

A fourth theme concerns *deployment in authentic educational settings* (in the wild, ecologically valid) and the conditions under which MMLA is usable beyond research pilots [91, 102, 117]. The deployment-focused work emphasizes practical barriers: sensor intrusiveness, installation and orchestration overhead, synchronization and maintenance issues, classroom disruption risk, and trade-offs among data quality, portability, affordability, and scalability. It also highlights a persistent socio-technical issue: multimodal data are often incomplete/noisy (due to device failure, environmental variation, or consent constraints), which directly affects perceived trustworthiness and increases the risk that stakeholders treat dashboards as *objective truth* when they are not [87, 142]. This notion of Human-AI partnerships in various stages of multimodal analysis is discussed in greater detail in Section 3.

Fifth, the literature consistently emphasizes themes related to *impact, ethics*, and the importance of *closing the learning-analytics loop*. Impact is defined not merely as “better prediction,” but as whether MMLA can facilitate improved *feedback, reflection* [35, 142], and *instructional decision-making* [34, 129]. This improvement often occurs through dashboards used during debriefs or in teacher-focused support tools [45]. However, reviews indicate a lack of substantial evidence of the causal impact on learning outcomes at scale, highlighting gaps in reporting and evaluation that hinder replication and generalization [5, 101, 118].

*Ethical considerations* are a recurring theme, underscoring the need for clearer protocols for communicating the purpose, obtaining informed consent for complex data collection, and governing access to specific data [5]. It is also essential to avoid creating a surveillance culture. Stakeholder acceptance tends to increase when the educational purpose and limitations of the analytics are explicitly defined and actionable [121].

Sections 3 and 4 present an end-to-end approach to deploying multimodal learning analytics (MMLA) in authentic K–12 classrooms and demonstrate its use through classroom case studies. Section 3 introduces an iterative, theory-aligned human–AI framework that structures MMLA as a staged pipeline, from multimodal data collection and modality-specific modeling to late fusion and the generation of actionable analytics, supported by a computational architecture for real-world implementation. It also addresses key deployment constraints through SyncFlow, an infrastructure for scalable capture, synchronization, and preprocessing of heterogeneous streams under conditions of noise and missingness. Section 4 operationalizes this framework through studies that measure and validate cognitive, affective, and social learning processes (e.g., SRL/SSRL and dyadic emotion regulation) using aligned video, audio, and log data. These studies employ stakeholder-informed constructs and codebooks, human–AI labeling supported by timeline-based inspection and LLM-as-Judge evaluation with human adjudication, and evidence-traceable Evidence–Decision–Feedback interventions via the Copa conversational peer agent.

# 3 METHODS: HUMAN-AI APPROACH TO MMLA

Following the MMLA problem framing, we present a human–AI framework for building multimodal learning analytics (MMLA) pipelines in K–12 classrooms (Figure 1). Purely human-driven approaches offer strong theoretical grounding and construct validity, but they are difficult to scale to the large, heterogeneous multimodal datasets generated in authentic classrooms [101]. Fully automated AI pipelines can process multimodal data at scale, but they may infer educational constructs without enough pedagogical context or transparent validation [143]. Our framework addresses these limitations by integrating complementary human and AI capabilities throughout the MMLA lifecycle. In this framework, humans provide educational meaning. They define theory-driven constructs, develop codebooks, interpret analytics, and validate AI-generated outputs. AI provides computational scalability. It supports multimodal sensing, representation learning, pattern recognition, multimodal fusion, and automated inference across heterogeneous datasets. Neither humans nor AI alone can produce MMLA that is both educationally valid and practically deployable in real classrooms. Instead, the framework operates as an iterative feedback loop [14, 124]. Human expertise guides AI development, AI produces scalable analytics, and human evaluation continually refines both the models and the educational constructs.

The framework therefore clarifies (i) how sensing technologies and AI methods support multimodal data acquisition, modeling, and analysis, and (ii) how researchers and educational stakeholders guide the definition, interpretation, validation, and refinement of constructs throughout the pipeline [46]. The resulting Human–AI partnership is organized as the five-stage process outlined below:

**Stage 1: Multimodal data collection**. The process begins with acquiring heterogeneous sensor data, such as video, audio, and system log files. Researchers and educational stakeholders determine which data sources can and should be collected based on the learning objectives, classroom context, school policies, privacy and consent requirements, and available infrastructure. Data collection and synchronization streaming technologies then support the scalable, time-aligned acquisition of these data streams, providing the foundation for subsequent extraction of modality-specific representations and learning analytics.

**Stage 2: Human–AI collaboration and construct definition**. An interdisciplinary team, typically including AI researchers and learning scientists, as well as stakeholders such as teachers, students, school administrators, and parents, determines which information to extract from raw data. The team develops theory-driven codebooks that link multimodal observations to learning and behavioral constructs valued by stakeholders, aiming to yield actionable educational insights [46]. These human-defined constructs guide our multimodal analyses, implemented with multiple AI algorithms, ranging from traditional AI classifiers to GenAI algorithms. The human codebooks inform the design of AI algorithms for feature selection, model development, and output interpretation, ensuring that automated analyses remain pedagogically meaningful, theoretically grounded, and actionable in authentic educational settings. In other words, this yields a trustworthy Human-AI workflow that combines AI's computational scale with human domain judgment, anchored by transparent data provenance, structured validation checkpoints, and continuous performance monitoring [46, 48]. Figures 1 and 2 illustrate these feedback loops, and Section 4 further elaborates on the classroom studies.

**Stage 3: Preprocessing and training for modality detection and interpretation**. Codebooks are used to train and refine deep learning and AI models to identify, extract, and interpret multimodal signals such as gaze, gestures, turn-taking, emotional states, and discourse. These models include computer vision, large language models (LLMs), vision-language models (VLMs), and other machine learning techniques for various data streams and educational purposes. Before training and analysis, data undergoes preprocessing, including segmenting into units (turns, events, activity phases) and quality control (filtering noise, managing missing data, removing corrupted files). Feature preparation involves normalization and standardization (audio levels, frame rates, text cleaning), anonymization to protect privacy (face blurring, removing names), and data augmentation to improve robustness across classrooms and devices. Human expertise guides development through iterative output review and fine-tuning cycles to ensure predictions align with educational constructs in Stage 2.

**Stage 4: Modality fusion and analytics generation**. The system integrates information across modalities to infer higher-level indicators of student performance and learning-relevant behaviors. We outline the computational frameworks and AI algorithms that automate multimodal fusion, segmentation, and classification of these educational constructs and analytics. To improve the robustness and reliability of these automatically generated classifications, AI-based quality assurance methods, such as LLM-as-Judge [24, 57], evaluate candidate segments against the codebooks and decision criteria developed in Stage 2, flagging uncertain or inconsistent classifications for subsequent human validation. Briefly, LLM-as-Judge methods use LLMs to evaluate output from other AI models, replacing or supplementing human judges. They are prompted with the task, rubric, and references to generate scores, rankings, or critiques. They scale quickly, are cost-effective, support rapid iteration, and provide detailed feedback. However, calibrating with human labels, using multiple judges or sampling, and conducting pairwise comparisons remain best practices, which motivates Stage 5 of our Human-AI framework for analyzing students’ learning behaviors [27].

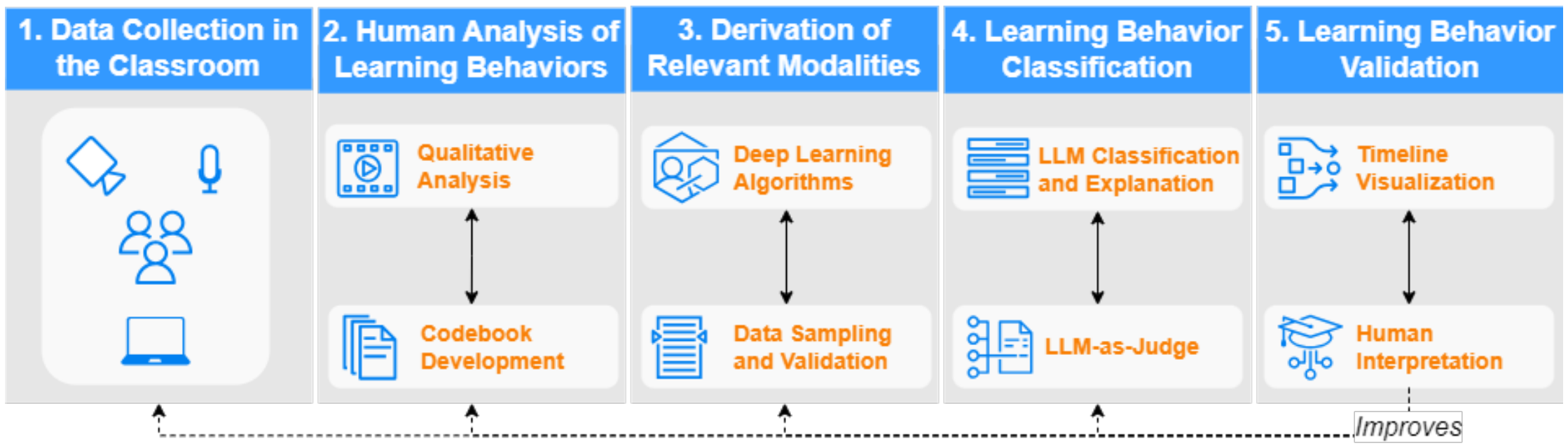

***Figure 1:*** *Human–AI framework for multimodal classroom learning analytics. Human experts define constructs and develop codebooks; deep learning models derive multimodal representations and classify behaviors. A timeline visualization tool enables expert validation and interpretation as the final step in the iterative loop, supporting error analysis and refinement of earlier stages to improve both annotations and model performance*

**Stage 5. Human Validation of generated** constructs. Creating effective and accurate MMLA pipelines requires an iterative process. In this context, validation by human experts and educational stakeholders is essential to improving all stages of the pipeline, including data collection methods, construct definitions and codebooks, modality-specific models, model training, multimodal fusion strategies, LLM prompting and evaluation, and expert-facing visualization tools used in educational applications. This is especially important when MMLA analyses are used to provide feedback to students and teachers. This validation-driven feedback loop is represented by the dotted “improves” link in Figure 1 and reflects the iterative refinement of the entire human–AI MMLA pipeline rather than any single component.

In the remainder of this section, we specify the operational purpose, expected output, and applicable methods for each stage of the human–AI MMLA pipeline. Stage 1 produces a synchronized multimodal dataset aligned with the learning context; Stage 2 produces theory- and stakeholder-grounded constructs, codebooks, and annotation criteria; Stage 3 produces modality-specific representations and model inferences; Stage 4 integrates those inferences into higher-level learning analytics; and Stage 5 produces validated analytics and refinement decisions that feed back into the preceding stages. The literature discussed in Sections 3.1–3.6 justifies the methodological choices available at each stage, rather than introducing a separate literature review. Section 4 then demonstrates how these stages and outputs were instantiated in our research: SyncFlow provides the collection and processing infrastructure (Section 4.1); the embodied-learning and emotion-regulation studies construct and validate multimodal learning analytics (Sections 4.2 and 4.3); and Copa translates evidence derived from those analytics into adaptive student support (Section 4.4).

## 3.1 Multimodal Data Collection

State-of-the-art multimodal learning analytics in K–12 classrooms integrate time-synchronized streams of classroom video, audio, and digital traces to capture various aspects of student-student and student-teacher interactions [15]. *Video streams* capture movements, posture, gestures, gaze, and group work. *Audio streams* are processed to infer both collaborative student dialogue and student-teacher interactions. *Digital traces* (log files) from learn-ing platforms, including learning management systems (LMS) and computer-based open-ended learning environments (OELEs), collect students’ problem-solving artifacts and extract features such as learning performance, cognitive and metacognitive behaviors, and additional parameters such as time-on-task [122].

Some classroom studies also incorporate wearable sensors to measure heart rate and pulse, thereby assessing students’ engagement and stress levels [64]. These data streams are fused and analyzed using machine learning models to infer behaviors and performance indicators, including attention, participation, collaboration quality, confusion, and progress.

Therefore, Stage 1 collects and time-synchronizes heterogeneous multimodal classroom streams so later inferences about learning are anchored to aligned, ecologically valid evidence rather than incomplete or decontextualized traces. Section 4.1 discusses the SyncFlow Platform, which provides the infrastructure to capture heterogeneous classroom data streams at scale and align them on a single, shared timeline, with deployment features that make that capture reliable in real settings.

## 3.2 Human-AI Collaboration, Coding Frameworks and Annotation

Because learning-related constructs such as engagement, collaboration quality, problem-solving strategies, and regulation are only partially observable, modern systems rely on multimodal datasets and labeling strategies that combine expert human coding with scalable weak supervision [46, 50]. Researchers commonly use *rubrics* grounded in learning sciences, e.g., SRL/SSRL phases [28, 96], collaboration roles [119, 126], engagement constructs [138], as well as on-task/off-task and help-seeking behaviors, and may augment them with *weak/implicit labels* to enable tuning of deep learning and transformer architectures, such as LLMs and VLMs, for automated recognition of behavioral constructs [29, 46, 130]. These coding frameworks are often organized as *ontologies* that connect observable cues to latent states, e.g., *emotions* via valence/arousal measures [9, 10] and *collaborative behaviors* [126] in terms of observed activities (through video modalities, diarized speech, and log file analyses) that can be mapped, for example, onto *metacognitive* constructs, such as planning, enacting, monitoring and reflection; and *collaboration roles*, e.g., initiator, explainer, facilitator, and recorder, enabling a consistent mapping across modalities and supporting interpretable models.

Overall, coding frameworks for Human–AI collaboration in K-12 focus on how AI supports learning and classroom norms. Researchers use dialogue/interaction act coding to label student–AI or teacher–AI turns (e.g., asking for hints, giving feedback, requesting clarification, correcting errors), alongside scaffolding and help-seeking frameworks that code the type and level of support (hints vs. explanations, prompting vs. telling, productive vs. unproductive help-seeking). SRL/learning-strategy coding tracks planning, monitoring, reflection, and revision when students use AI tools for writing, problem solving, or studying. Finally, assessment-integrity and epistemic cognition codes capture verification behaviors (checking sources, testing answers, citing), overreliance, and how students justify or critique AI outputs—issues especially salient in schools.

High-trust labels from domain experts ensure that synchronized multimodal data streams reliably map to cognitive or pedagogical constructs, dictating whether automated models amplify accuracy or propagate systemic bias [37, 132]. To ensure trustworthiness in human coding, studies typically report *inter-rater reliability* (Cohen’s $\kappa$ and Krippendorff’s $\alpha$) with coder training, calibration rounds, and adjudication, alongside *validity evidence*, e.g., content validity via theory alignment; convergent validity against learning outcomes or external instruments; and predictive validity in downstream models [92, 112]. This creates a human–AI workflow where humans define constructs and quality-control labels, while computational models learn representations and fuse modalities. Iterative error analysis is employed when designing these multimodal analysis pipelines; when diarization or gaze estimation fails, the feedback can inform rubric refinement, re-segmentation, and targeted relabeling (active learning) to steadily improve both annotation quality and model performance.

In summary, Stage 2 produces theory-driven, stakeholder-relevant constructs and codebooks that map observable multimodal cues to learner behaviors, ensuring that the analytics target educationally meaningful phenomena and support construct-valid interpretation. Section 4.2 discusses in more detail (a) the theoretical framing used to define constructs and (b) the learning-sciences-driven codebook that links observable multimodal cues to SRL/SSRL phases, as part of an embodied learning classroom study conducted in a middle school classroom. Similarly, the emotion regulation study in Section 4.3 describes the mapping from valence/arousal to learning-centered emotions, guided by an expert codebook grounded in prior literature and domain expertise.

## 3.3 Preprocessing and training for modality detection and interpretation

State-of-the-art multimodal classroom analytics begin with tailored signal preprocessing for each data stream. Approaches vary by modality; for instance, audio streams may use traditional filtering and neural network methods for denoising, along with voice activity detection and speaker diarization to convert audio to text for conversation analysis. Video preprocessing may involve stabilization to remove high-frequency noise and jitter, deep learning algorithms for tracking movement, affect, gaze, and gestures, and integration with other data types to create meaningful episode segmentation via change-point detection [103].

Signals across modalities can be normalized (e.g., using camera geometry for gaze and pose normalization and loudness for audio normalization) before aligning them on a shared timeline. Pipelines typically employ feature engineering and representation learning, using acoustic features such as prosody and intensity, gaze metrics such as fixations and saccades, motion, pose, and gesture descriptors, and conversational features such as dialogue acts and semantic markers. These domain-specific descriptors are increasingly enhanced with deep learning to produce embeddings, such as audio embeddings via wav2vec2, vision embeddings using ViT/CLIP, and text embeddings with transformers [68]. Self-supervised pretraining and contrastive learning can improve robustness to noise and limited labels [106]. The goal is to create representations that downstream computational algorithms can analyze to derive constructs related to learners’ performance and behavior.

The preprocessing and representation methods described above constitute the first half of Stage 3; its second half uses these representations to train and fine-tune *modality-specific models* that detect and interpret the constructs defined in the Stage 2 codebooks. For video streams, this includes fine-tuning pretrained vision models for gaze, gesture, posture, and facial affect recognition; for audio streams, training classifiers on prosodic and spectral features and adapting speech models to diarized classroom conversations; for text, fine-tuning transformer-based language models on educational discourse; and for log data, training classifiers on features extracted from students’ problem-solving traces. Because pretrained models are typically developed on data collected outside classrooms, fine-tuning with human-labeled classroom examples is essential for handling the noise, occlusion, and overlapping speech that characterize authentic settings. Human experts remain in the loop through-out this stage: they review model outputs against the codebook, identify systematic errors, and guide successive fine-tuning cycles. Section 4 presents concrete instantiations of these methods in classroom studies.

In addition to preprocessing, Stage 3 of our Human-AI pipeline trains and iteratively refines modality-specific AI models (e.g., vision, speech, language, log parsers) to reliably extract interpretable representations (e.g., gaze, gesture, discourse, affect) that operationalize the codebook indicators under noisy classroom conditions. For example, vision pipelines often begin with preprocessing (face/hand detection, de-identification, frame-rate normalization, temporal segmentation), then apply pose/landmark extractors (e.g., [88]) and spatio-temporal encoders for action/gesture (e.g., [43]), optionally followed by transformer models to capture classroom interaction dynamics. For audio and turn-taking, methods include voice activity detection and speaker diarization (e.g., [19]) and prosodic and conversational features to model speaker shifts and coordination.

The SyncFlow Platform, discussed in Section 4.1, outlines our Stage 3 implementation by describing the operational mechanism that runs modality models during and after sessions (i.e., the compute layer for vision/audio models that produce representations used downstream). Further, the embodied learning classroom study in Section 4.2 provides a clear, direct description of the modality detection and interpretation models that are run to extract observable indicators, which are later fused and labeled as SRL/SSRL behaviors (Stage 4). Similarly, Section 4.3 on Multimodal Affect analysis discusses the training and refinement of unimodal affect models (vision/speech/text), including bias auditing and targeted fine-tuning, which aligns with Stage 3’s iterative refinement of modality-specific AI models.

## 3.4 Multimodal Fusion and Modeling

MMLA increasingly treats data fusion as the central mechanism for integrating heterogeneous evidence on learners’ cognition, metacognition, affect, and behavior into a unified representation that enables richer inference and more adaptive interventions than unimodal approaches. Classical fusion taxonomies distinguish early fusion (i.e., feature-level concatenation to capture inter-modal interactions), late fusion (i.e., decision-level combination of modality-specific models), and hybrid fusion, which includes multiple integration points. However, recent work argues that these categories can be too coarse because the boundary between “raw” and “processed” features is often ambiguous in practice. To address this, contemporary reviews introduce mid fusion, motivated by the “observability line”: early fusion combines unprocessed observable features, mid fusion combines observable but moderately processed features, and late fusion merges features that have crossed into hypothesis space (i.e., model inferences) [29]. Alongside these, co-attention mechanisms have become a prominent fusion strategy for explicitly modeling cross-modal dependencies by learning where (and when) one modality should attend to another.

On the modeling side, the dominant trend is toward architectures that capture complex cross-modal and temporal structure, including multimodal transformers for flexible fusion and attention-based alignment [82]; temporal models such as RNNs and TCNs for sequential classroom traces [25]; graph neural networks for relational settings (e.g., peer interactions, discourse networks, or sensor-user-context graphs) [41]; and emerging diffusion models for generative multimodal representation learning and imputation [144].

Key open challenges remain, including aligning asynchronous signals, handling variable sampling rates, and addressing missing modalities, which drive interest in learned align-ment, robust training objectives, and principled imputation [35, 102]. Deployment-oriented state-of-the-art approaches also emphasize personalization via student-level embeddings, meta-learning, and domain adaptation, as well as continual learning (to handle drift across lessons/terms) and federated learning to scale across classrooms while preserving privacy [59]. Finally, foundation and large multi-modal models (LMMs) offer opportunities for transferable representations and unified reasoning across text/audio/video/sensor streams [26, 77]; however, educational settings constrain their use due to privacy, cost/latency, interpretability, and the need for calibration to local contexts and pedagogical validity [110, 111].

In summary, Stage 4 integrates modality-specific outputs (often via late fusion) to infer higher-level learner behaviors and performance indicators, while using scalable AI quality checks (e.g., LLM-as-Judge against the codebook) to flag uncertainty and improve classification robustness. Again, the embodied learning classroom study discussed in Section 4.2 uses model outputs from gaze, gesture, speech, and logs to produce behavior segments/classes that represent SRL and SSRL indicators. Similarly, Section 4.3 presents Stage 4 as the step where vision, speech, and text are combined to infer emotion-related constructs/episodes relevant for regulation/support.

## 3.5 Human validation of generated constructs

Recent advances in Human-AI validation of MMLA integrate robust human-centered measurement techniques with iterative, model-driven enhancements [6]. On the human side, prominent methodologies focus on ensuring construct validity and reliability [23]. This is achieved by having stakeholders collaboratively develop codebooks that map multimodal evidence types (e.g., gaze, gesture, speech, and logs) to educational constructs. Annotators are trained with anchor examples, and quality is maintained through measures such as inter-rater reliability (e.g., Krippendorf’s $\alpha$) and adjudication processes. Validation increasingly follows an active-learning loop in which models highlight uncertain or significant segments for focused labeling, thereby minimizing annotation costs while improving coverage of edge cases [22, 29, 46]. Best practices also include conducting error audits categorized by context (e.g., task type or classroom environment) and by learner subgroups to identify systemic issues. Additionally, a *human-in-the-loop approach* reviews model rationales and intermediate features (e.g., diarization quality and turn boundaries) rather than relying solely on final labels [46].

A growing number of automated systems enhance workflows by incorporating programmatic and model-based evaluations, enabling validation to scale while maintaining some degree of human oversight. A typical approach uses LLMs or VLMs as judges, applying similar prompts to conduct checks against established rubrics, such as ensuring consistency between labels and definitions, verifying the sufficiency of evidence, and resolving disagreements among annotators [57]. Results are typically presented in a structured format (including scores, referenced evidence or timestamps, and uncertainty levels) to facilitate auditing. These automated judges perform best when informed by extracted features or aligned summaries and calibrated against expert evaluations [81]. They act as filters, identifying items that require further review rather than making final decisions. Additional forms of automated validation include constraint-based tests (e.g., rules for temporal consistency), self-consistency measures, ensemble agreement checks, and data-centric diagnostics to detect distribution shifts and annotation errors [89]. The prevailing view is to adopt a multi-layered validation system: automated judges and consistency checks support scaling and sorting, while periodic involvement of human adjudicators and stakeholder reviews help preserve construct validity, fairness, and educational relevance [29, 46].

Given the challenges of inferring from complex, noisy multimodal classroom data, Stage 5 focuses on human validation of the generated learning and learning behavior-related constructs, supported by AI methodologies such as LLM-as-Judge. It uses expert and stakeholder review (supported by timeline-based inspection and iterative error analysis) to verify and correct AI-generated behavior labels and to feed findings back to improve data capture, constructs, models, fusion strategies, and evaluation criteria across the pipeline. Section 4 elaborates on our approaches to implementing Stage 5 and emphasizes calibration with human labels that are validated through inter-rater reliability. Similarly, the human-in-the-loop emotion recognition approach described in Section 4.3 discusses bias audits, mitigation, and validation before multimodal fusion.

## 3.6 Closing the Loop

Once validated, MMLA outputs can close the learning analytics loop through several complementary interfaces. Teacher- and researcher-facing dashboards and timelines remain common tools for inspection, reflection, and instructional decision-making [34, 45, 142]. Conversational pedagogical agents are an emerging learner-facing mechanism that translates evidence-based analytics into adaptive feedback during learning. Section 4 illustrates both routes: multimodal timelines support human interpretation and iterative refinement in Sections 4.2 and 4.3, while Copa demonstrates an analytics-to-action approach for direct student support in Section 4.4.

# 4 MMLA IN CLASSROOM STUDIES

In this section, we focus on the multimodal learning analytics (MMLA) approaches we have developed and implemented in classroom settings. As noted earlier, multimodal data offers valuable insights into students’ learning performance and behaviors. However, collecting, aligning, preprocessing, analyzing, and extracting actionable information from this data can be challenging. To address these challenges, our Open-Ended Learning Environments (OELE) lab has created SyncFlow, an open-source, cloud-first platform for MMLA [133]. SyncFlow provides a comprehensive system for collecting, synchronizing, processing, storing, and using multimodal data in computer-based learning environments. We have used SyncFlow to build a reconfigurable multimodal analytics pipeline, as shown in

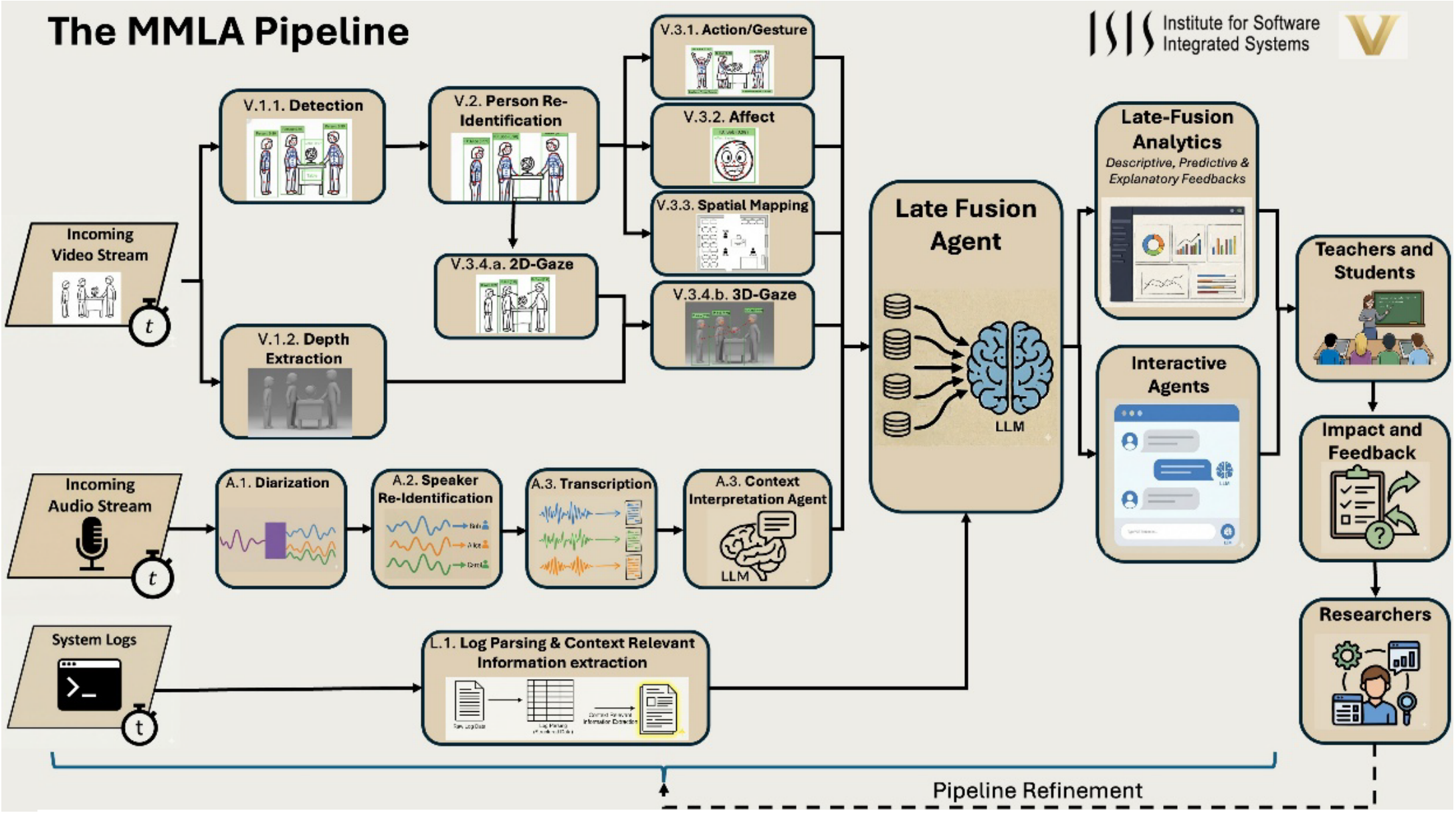

***Figure 2**: The MMLA Computational Pipeline*

Figure 2.

In the remainder of this section, we provide a brief overview of the SyncFlow platform for multimodal data collection and analysis. We then highlight MMLA applications that integrate SyncFlow into classroom settings and link our analysis methods to the stages of our Human-AI pipeline. First, we present a multi-agent late-fusion MMLA pipeline that analyzes students’ learning behaviors in embodied learning environments, where students enact scientific processes in small groups in a classroom [46]. Next, we present an approach to multimodal emotion recognition in student dyads as they work on computational modeling tasks in the Collaborative Computational STEM (C2STEM), a computer-based OELE that we deploy in classroom studies [66]. Finally, we present an intelligent, conversational agent, Copa, also deployed in the C2STEM learning environment, that serves as a knowledgeable peer and supports students when they encounter difficulties with their computational modeling tasks in the OELE [31]. Copa exemplifies how we close the loop, i.e., how the results of our Human-AI MMLA approach are used by an intelligent conversational agent to provide feedback to students as they work on their problem-solving tasks.

## 4.1 The SyncFlow Platform

SyncFlow is a cloud-first, session-based platform for collecting time-aligned multimodal classroom data. It models each learning activity as a secure TLS/HTTPS session (a LiveKit[1] room) within a project-scoped deployment unit. During a session, browser-based computer learning environment clients (e.g., student laptops) and classroom IoT devices and sensors (e.g., room cameras and microphones) connect through LiveKit’s SFU streaming infrastructure. RabbitMQ[2]-based orchestration automates device participation, eliminating the need for researchers or technical staff to manually coordinate device joins, recordings, and configuration at classroom scale. Figure 3 illustrates the SyncFlow Platform configuration.

Session outputs are captured using LiveKit Egress for media recording and extraction, along with SyncFlow’s custom data-message extraction to persist non-media artifacts such as learning environment logs and chat. All outputs are stored in project-specific S3 buckets to support reliable archival and downstream analysis. This design addresses common multimodal learning analytics challenges, including data loss or corruption, temporal misalignment across modalities, and non-reusable pipelines that fail to scale across deployments.

SyncFlow supports heterogeneous, time-aligned data capture by using the session as a shared temporal reference. Participant webcam video and microphone audio, classroom-wide audio/video streams, and synchronized event and log streams from the computer-based learning environment are anchored to a single session timeline, simplifying multimodal fusion and post hoc analysis [45].

A recent deployment in a sixth-grade classroom illustrates the system’s operational characteristics. Students collaborated on a problem-solving activity while their laptops streamed audio/video and logged learning-environment data upon login, and room devices joined concurrently to capture group and classroom dynamics. Over five days, the system collected approximately 32 GB of multimodal data, with roughly 70–90 concurrent streams. The deployment also yielded practical lessons, such as handling multiple output files when students reconnect and improving capture quality by adding microphones and cameras. Overall, the unified platform was less fragile than manual “stitching” workflows.

[1] https://docs.livekit.io/intro/basics/rooms-participants-tracks/rooms/

[2] https://www.rabbitmq.com/

For deep learning pipelines, SyncFlow extends streaming sessions with LiveKit Agents3: context-aware bots that join sessions, subscribe to media tracks, and automate processing. This enables scalable real-time or near-real-time inference using Kubernetes4 and model-serving endpoints (e.g., Seldon Core5), with optional integration of third-party services. In a mature pipeline, speech transcription (e.g., via Deepgram6) and video-based affective inference (e.g., HSEmotion) produce analytics. These analytics, together with learning-environment logs, feed an LLM-based session summarizer powered by GPT-4. The resulting artifacts are integrated into a multimedia reflection timeline that supports learning-science analysis of collaborative behavior.

The platform achieves a “timeline-ready” turnaround of approximately 5–6 minutes after a session ends. SyncFlow’s primary contribution is not novel individual components, but an open-source, deployable integration of streaming, orchestration, storage, and scalable AI that reduces the need for continuous on-site technical oversight. Remaining gaps include manual CPU/GPU resource management, motivating future automation via CI/CD-style infrastructure provisioning.

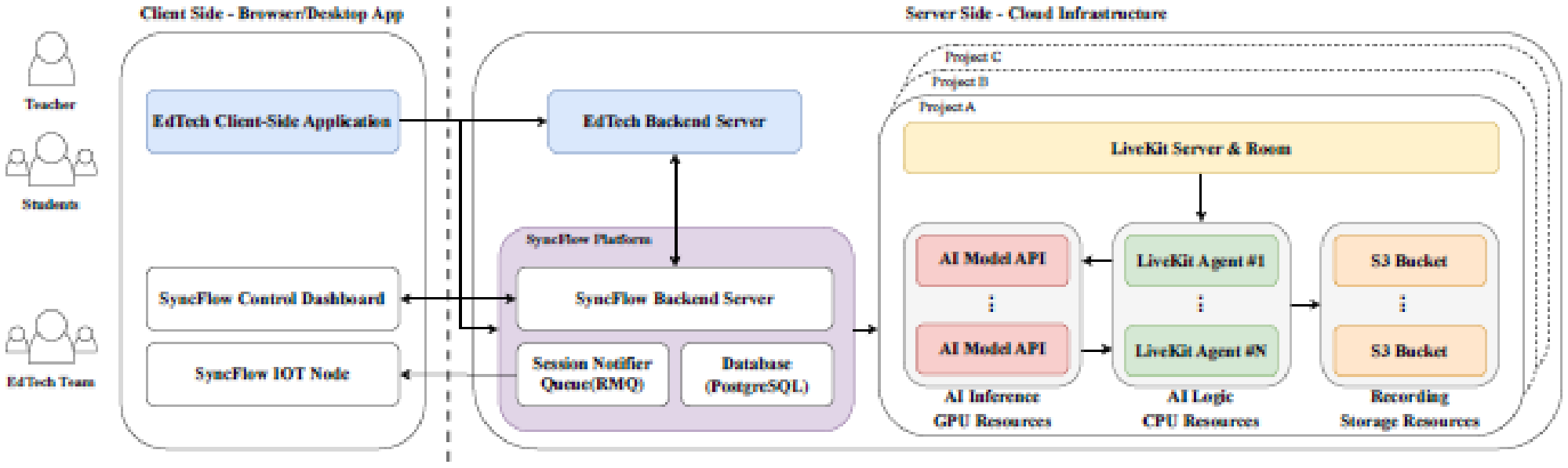

***Figure 3**: The SyncFlow Platform Architecture: It consists of modular components enabling efficient resource management and orchestration for MMLA applications. [133]*

## 4.2 Human-AI Approach for MMLA in an Embodied Learning Environment

Embodied learning is an educational approach that emphasizes the role of bodily action and sensory experience in cognition, potentially enhancing conceptual understanding and cognitive development [90]. It integrates movement, gesture, speech, and interaction, including in mixed-reality environments that blend physical and virtual spaces to support engagement with complex scientific concepts through role-based participation in a system [84], [36].

In an embodied learning study, elementary students participated in a mixed-reality simulation of photosynthesis (see Figure 4). We developed and demonstrated a robust human-in-the-loop AI framework to examine how students regulated their learning, focusing on both individual self-regulated learning (SRL) and collective socially shared regulation of learning (SSRL) [46]. During the activity, students took on roles such as water, carbon dioxide, oxygen, and sugar molecules, coordinating their movements and timing (e.g., assembling at the chloroplast when sunlight was available) to enact photosynthesis. In collaboration with learning science researchers, we created an MMLA pipeline in which human researchers initially served as validators (a Human-AI approach) to identify and operational-ize key regulatory processes: planning, enacting, monitoring, reflecting, and interacting. These processes were visualized on a timeline to reveal patterns and changes in students’ regulatory strategies over time in an authentic classroom context.

[3] https://docs.livekit.io/agents/

[4] https://kubernetes.io/

[5] https://www.seldon.io/solutions/core/

[6] https://deepgram.com/

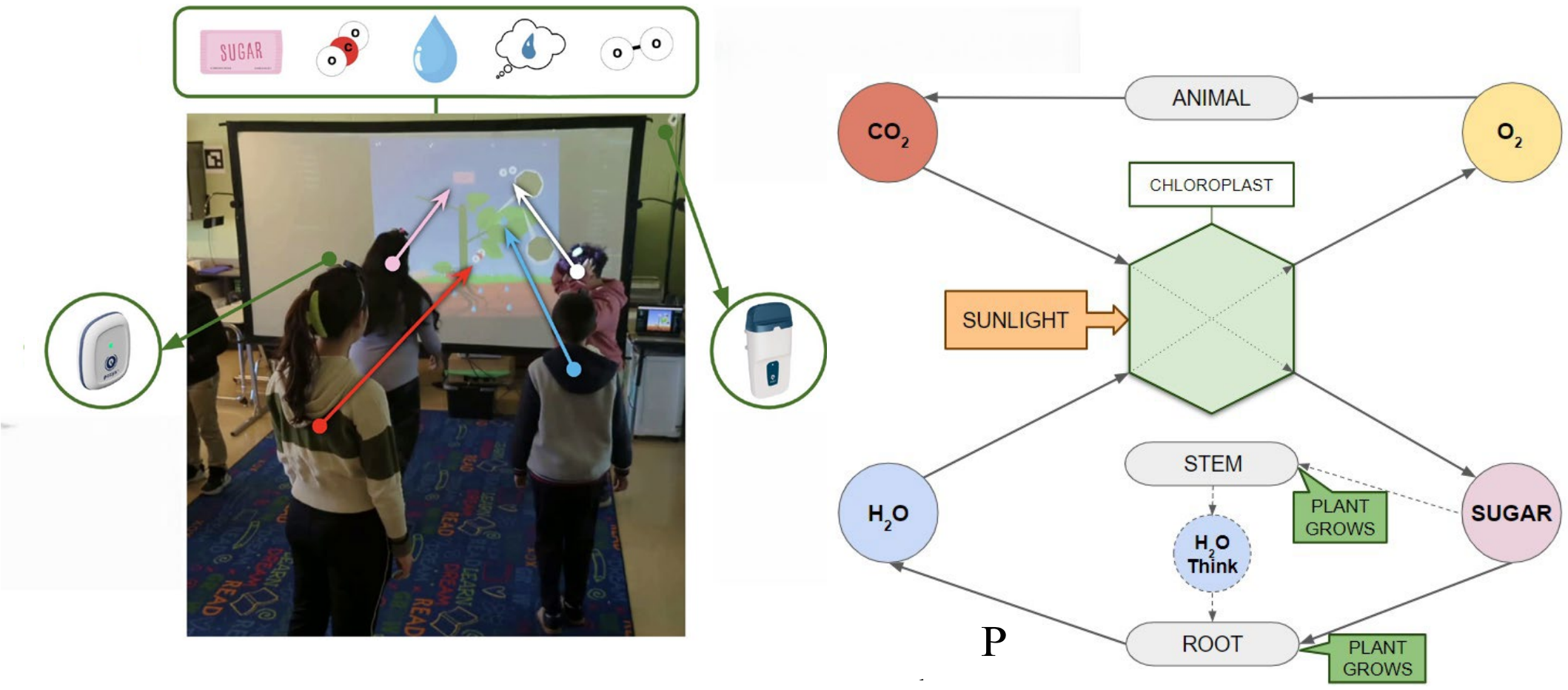

***Figure 4**: (Left) Mixed-reality embodied learning environment with a simulation screen in front. (Right) The photosynthesis model is shown as a closed loop of state transitions. [46]*

### 4.2.1 Theoretical Framework

Multimodal analyses draw on Winne’s SRL model [139], which conceptualizes regulation as a cyclical process in which learners interpret task definitions and progress through *planning, enacting, monitoring*, and *reflecting* phases to accomplish their problem-solving tasks. The SSRL framework extends SRL to groups, emphasizing how teams negotiate shared goals and strategies during problem-solving [60, 105]. In this work, we labeled students' collaborative behaviors as *interactions*. In collaborative classrooms, regulation is frequently distributed and overlapping, monitoring can occur concurrently with interaction, and regulatory activity may fluctuate in response to environmental complexity.

Grounded in embodied learning, the SRL/SSRL approach assumes that sense-making emerges through coordinated movement and social interaction in a mixed-reality photosynthesis simulation. Students externalize conceptual understanding through embodied actions, including movement and peer coordination. To connect theory and measurement, a learning-sciences-driven codebook specifies observable indicators of regulatory processes (see [46]). The framework supports temporally aligned multimodal analysis by triangulating movement, gaze/gesture, speech, and system logs into higher-level SRL/SSRL constructs, with human validation to ensure that automated inferences align with theoretical and instructional intent. This represents Stage 2 of the Human-AI framework, which operationalizes SRL and SSRL through theory-driven codebooks developed by learning scientists. Implementing Stage 2 required multiple iterations to achieve sufficient inter-rater reliability among the learning scientists who developed the codebook definitions of the five metacognitive processes and to align the Humans and AI by refining the prompts and chain-of-thought examples, ensuring that the labels produced by the late-fusion LLM were highly accurate.

### 4.2.2 MMLA data collection, preprocessing, and analyses

Stage 1 of our Human-AI pipeline encompassed the study’s multimodal data capture, fo-cused on embodied, socially situated activity in a 4th-grade classroom during a mixed-reality photosynthesis simulation. Students enacted the simulation while wearing Pozyx motion-tracking tags that streamed indoor position coordinates into the system, representing each student as a molecule moving in real time. The classroom was instrumented with four cameras to minimize occlusion and provide multi-angle coverage of both the play space and observers. Students wore wireless head-mounted microphones to capture intelligible speech in a noisy room. In parallel, the system produced time-stamped logs of game events (e.g., day/night transitions, molecule state changes, object-touch actions) alongside the motion-tracking stream. A screen recording of the simulation provided additional context and supported validation of what students could see and respond to.

Because streams operated at different sampling rates (video frames, audio segments, log events, and motion coordinates), the pipeline required precise time alignment before higher-level inference. We addressed this with SyncFlow (Section 4.1), which synchronized collection and storage across modalities so downstream processing could reference a shared timeline. This alignment enables late fusion: modality-specific analyses (vision, audio, and logs) remain separate but temporally synchronized, and their outputs are combined only after feature extraction. As shown in the architecture overview (Figure 2), multimodal capture feeds parallel ML pipelines that extract gaze, gesture, movement, speech, and in-game state/action indicators; an LLM then integrates these time-stamped features in a late-fusion step.

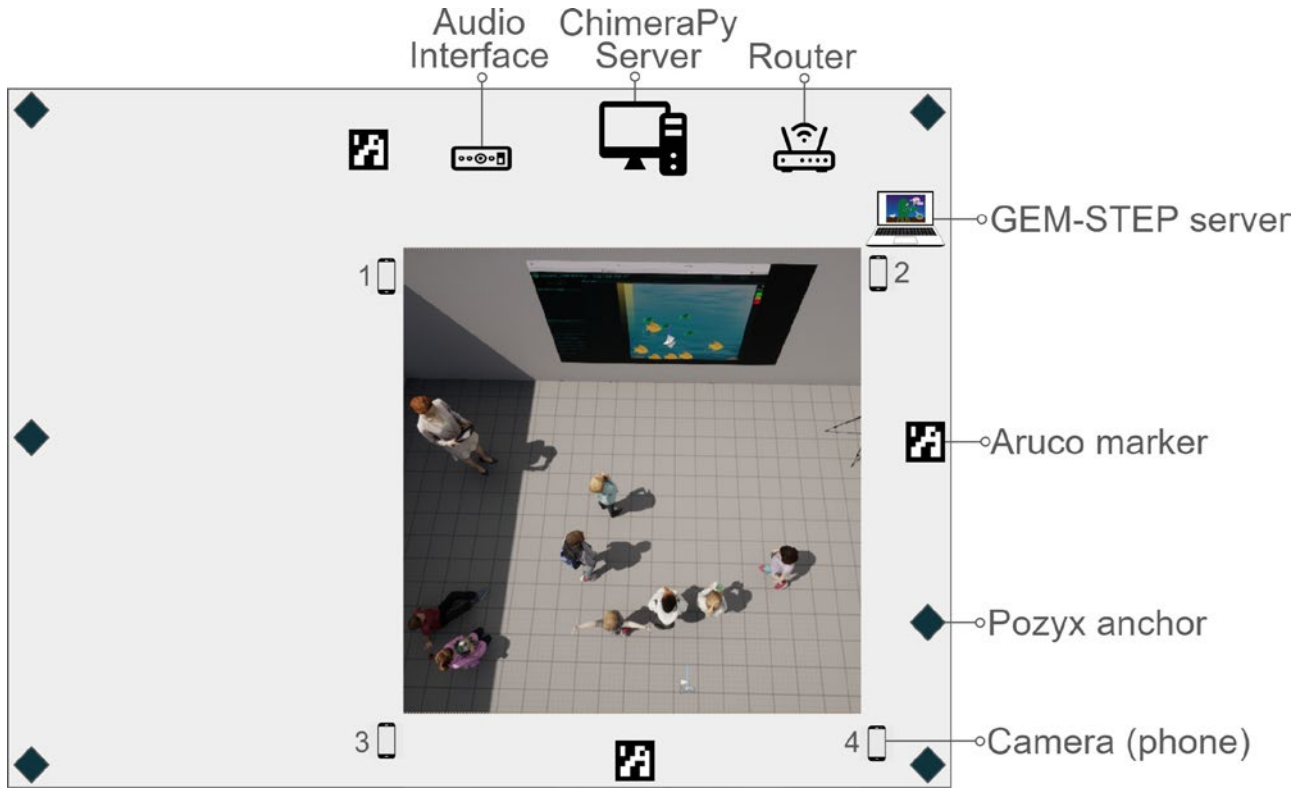

***Figure 5**: Top-down classroom layout showing the play area, projection screen, Pozyx system, cameras, wireless router, audio interface, server, teacher, and students playing and observing [46].*

Preprocessing, described in Stage 3 of our Human-AI framework, converted raw recordings into structured features for LLM prompting. For vision, person re-identification (ReID) preserved student identity across movement and occlusions, enabling per-student tracklets. Gesture recognition used pose and hand keypoints, combining a YOLOv8 pose model with MediaPipe Hands. 3D gaze estimation combined face-based gaze direction (L2CS-Net) with monocular depth estimation (ZoeDepth) and a calibrated 3D classroom model to infer likely objects of interest. Audio was denoised, transcribed, and diarized using WhisperX and Pyannote-based diarization, though overlap and attribution errors required human correction. Log preprocessing extracted molecule states, touch actions, and movement/stationary labels; motion coordinates were down-sampled and smoothed to reduce jitter, and tag-to-student mappings were verified against video.

Aligned feature streams were then provided to a late-fusion LLM (Stage 4 of the Human-AI framework), which used codebook-informed prompts to label SRL/SSRL behaviors (Planning, Enacting, Monitoring, Reflecting, Interacting), thereby producing Stage 4 analyses. Outputs were presented for human validation in an interactive timeline (Figure 6), enabling iterative refinement of both the pipeline and the interpretations. This constituted Stage 5, i.e., expert validation to verify AI-generated analytics and iteratively refine the entire multimodal behavior analysis pipeline.

### 4.2.3 Study results and impact

Our results are primarily derived from an empirical case study that examines metacognitive learning behaviors and trends among students as they engage with the photosynthesis model in two science classes. The study shows that a multimodal, LLM-based late-fusion pipeline can automatically segment and label students’ SRL/SSRL behaviors in an embodied mixed-reality classroom environment by integrating signals from multiple modalities. Readers are referred to Fonteles et al. [46] for a more comprehensive discussion of the results and their derivation from multimodal analyses. Applied to ~40 minutes of data across two enactments of a photosynthesis scenario (with four fully consented students), the system produced 470 behavior segments across five metacognitive categories: Planning, Enacting, Monitoring, Reflection, and Interacting. Enacting was dominant (66.4%), followed by Interacting (15.5%), consistent with the task’s physical and collaborative nature. The behavior timeline also showed an increase in Interacting on Day 2, suggesting the pipeline captured evolving collaboration patterns across repeated participation.

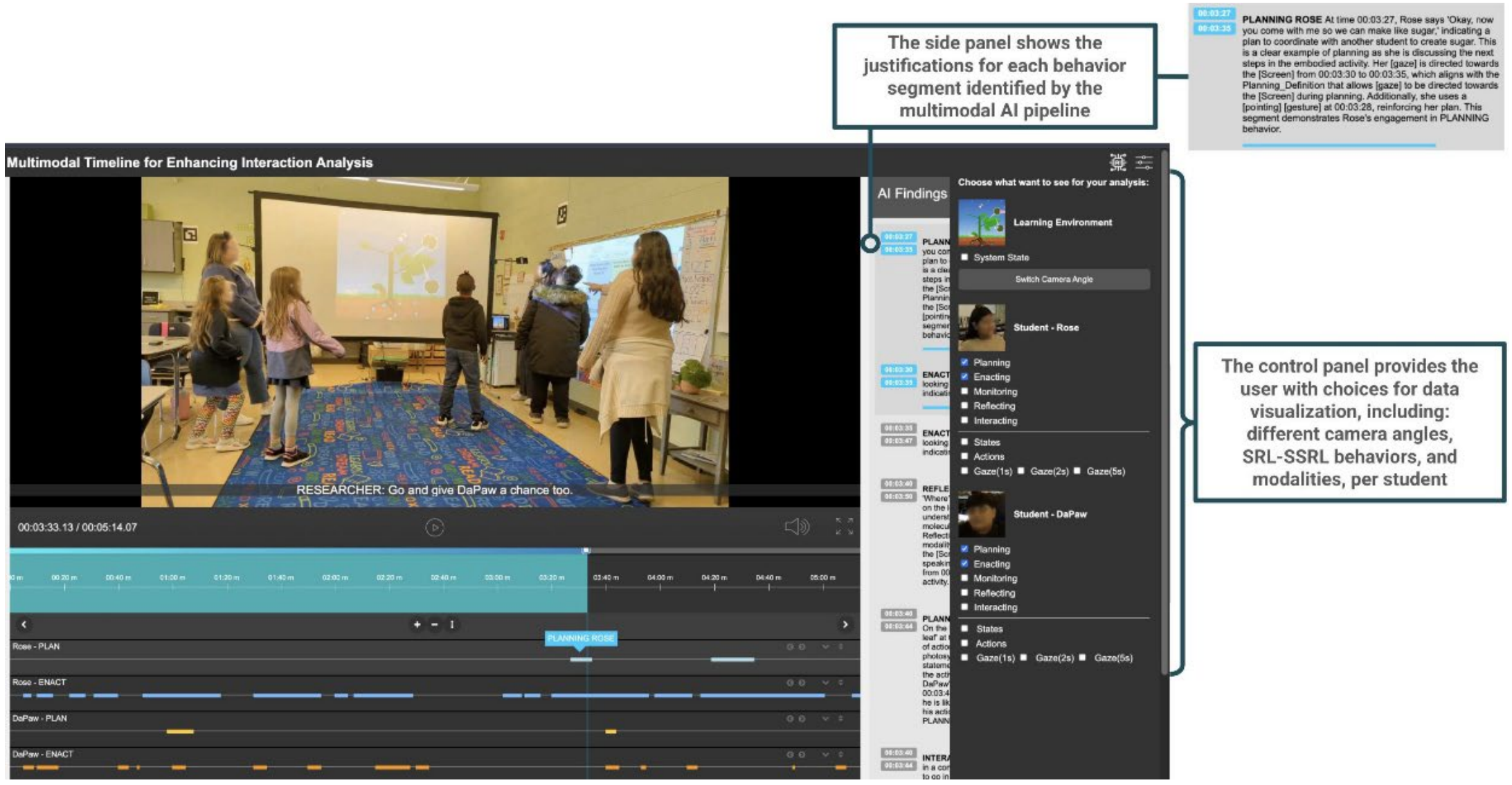

***Figure 6**: The multimodal timeline integrates a video player, color-coded tracks of SRL-SSRL behaviors, and a side panel with justifications. Users can filter the display by student and behavior (for example, this figure shows two students and only their planning and enacting behaviors). Users can click on segments or justifications to navigate directly to the corresponding video moments for evaluation [46].*

A second key result concerns human evaluation and limitations. Learning scientists used the interactive timeline to validate and critique the LLM’s classifications, reporting that the system was often accurate for more observable categories, such as Enacting and Monitoring. The LLM’s justifications (grounded in tracked multimodal cues) supported interpretability and helped highlight instructively relevant moments that might be missed in manual reviews. At the same time, human validation revealed recurring challenges: overlapping behaviors (multilabel ambiguity), difficulty disambiguating more inferential catego-ries such as Planning and Reflecting, and errors linked to classroom conditions (e.g., overlapping speech and attribution). These findings demonstrate feasibility while pointing to clear improvements, such as refining codebook rules, expanding temporal context windows, and scaling validation.

#### 4.2.4 Increasing Reliability through Automated Verification

Through extensive analysis of multimodal classroom embodied learning data, we found that expert human validation, as explained in Figure 6 and detailed in Fonteles et al. [46], did not scale well in classroom settings, where the volume of collected data would overwhelm human coders. These settings produce large, heterogeneous, and “messy” data streams, including video from multiple cameras, multichannel audio, and dense system logs that must be interpreted together and in temporal context. In the same classroom study reported in Section 4.2.3, we collected 288,000 video frames, 280 minutes of audio, and 7,246,033 log entries from nine students (four from the group in Section 4.2.3 and five others who formed a second group). The large volume of multimodal data streams made comprehensive manual checking infeasible. Additionally, multimodal behavior labels (e.g., monitoring vs. reflecting) can be ambiguous, overlap, and span across time. Validating whether a segment is labeled correctly often requires reviewing multiple camera angles and the context surrounding segment boundaries, which is time-consuming and requires significant researcher resources. As a result, manual evaluation is typically limited to subsets of the data, increasing the risk of missed errors and inconsistencies.

Recent literature reports *LLM-as-a-Judge* approaches [65], which shift LLM functionality from generating outputs to evaluating them using (1) evidence, (2) explicit criteria (e.g., the codebook and rubrics), and (3) a candidate decision. The model outputs judgments such as CORRECT/INCORRECT, along with justifications. While this idea has been applied to text-centric benchmarks, our approach targets multimodal temporal behavior segments [47]. Motivations include reducing expert burden, enabling rapid benchmarking of model and prompt variants, and providing a scalable quality-assurance layer to triage what humans must review.

We developed an automated evaluation protocol for multimodal behavior labeling. Our late-fusion LLM (CoTAL) [32] generated behavior segments and labels for Planning, Enacting, Monitoring, Reflecting, and Interacting. A separate zero-shot Judge LLM assessed whether each proposed label was correct, using codebook criteria and feature summaries provided in a CSV-like format. To minimize bias, we excluded the labeler’s rationale from evaluation. We tested robustness by varying the Judge LLMs’ prompting policies to balance precision and recall, applying self-consistency across multiple sampled reasoning chains via majority voting, and comparing text-only judges to visual-language model (VLM) judges that also processed raw video input.

We evaluated performance on a balanced validation set of 78 human-judged segments, plus perturbed controls to ensure equal numbers of correct and incorrect cases, for a total of 124 segments (62 correct, 62 incorrect). The baseline GPT-5 judge achieved 73.0% accuracy and an F1 score of 77.2 (precision 66.6, recall 91.8), illustrating why balancing is needed to avoid “always correct” shortcuts. Prompt policies shifted decision boundaries as intended: strict prompts raised precision, and lenient prompts raised recall. Maximum-precision and maximum-recall policies delivered the best single-pass performance (about 74.6% accuracy and an F1 score of 78.9). VLM judges improved with video input, but the top text-only LLMs (e.g., GPT-5/GPT-4o/Qwen3) still outperformed VLMs when given structured multimodal feature summaries, suggesting that curated symbolic representations can be more effective than raw visual/audio input in complex classrooms. Test-time scaling via self-consistency improved robustness, with 15-sample voting reaching 76.2% accuracy and an F1 score of 79.7. Finally, in a human audit of the best configuration at scale (624 segments; 125 reviewed), the judge reached 87.2% agreement with experts (109/125), with most errors stemming from overaccepting minimal evidence (notably for Enacting), ambiguity in brief Planning/Reflecting utterances, and occasional temporal misalignment.

The findings indicate that LLM-as-a-Judge is a viable and scalable evaluation layer for multimodal embodied learning analytics, particularly for assessing self-consistency. Judgment behavior is sensitive to prompt framing, and structured multimodal feature summaries can achieve strong performance even without raw video. The study further demonstrates the effectiveness of the Human–AI approach and provides an end-to-end instantiation of all five pipeline stages. Results also highlight a symbiotic division of labor in which the AI automates analysis of large, complex datasets, while human researchers contribute domain expertise for interpretation and inference. Finally, LLM-as-a-Judge suggests that combined Human–AI approaches can scale validation procedures, thereby improving the reliability and trustworthiness of multimodal analyses required in education and training contexts.

## 4.3 Multimodal Emotion Regulation in Collaborative Learning Environments

Collaborative problem-solving in complex STEM environments requires students to regulate their individual and team cognition, metacognition, and emotions to become effective learners [148]. Emotions such as confusion, frustration, boredom, engagement, and delight arise from cognitive and metacognitive demands and influence how students communicate, debug code, and reach a shared understanding when building complex computational models in C2STEM (see Section 4.4.3 [9, 10] for details on C2STEM). For instance, confusion can drive inquiry, frustration can motivate or hinder progress, and sustained engagement facilitates joint reasoning. Understanding why some groups maintain productive collaboration while others struggle hinges on how they collectively manage these emotions [40].

In this section, we apply our Human-AI approach to develop an analysis pipeline for multimodal emotion regulation as students work together to better understand collaborative learning dynamics. Using synchronized video, audio, transcripts, and interaction logs, we identify emotional states at the utterance and video-frame levels and track their alignment over time. As students work on problem-solving tasks in pairs in the C2STEM environment, we view regulation as transitions between aligned and misaligned emotions. This approach goes beyond static emotion detection to examine how groups repair, transform, and stabilize affective states to enhance collaboration and overall performance.

### 4.3.1 Theoretical Foundations of Collaborative Emotion Regulation

Emotion regulation has traditionally been conceptualized as an intrapersonal process. Gross’s (2015) process model describes how individuals influence the emotions they experience, when they experience them, and how they express them [56]. In collaborative learning, however, regulation is also interpersonal. Research on socially shared and co-regulated learning shows that partners monitor and respond to each other’s cognitive and affective states while pursuing shared goals [12, 69]. To capture this dyadic structure, we define emotional alignment as both partners expressing the same learning-centered emotion within the same time interval, and misalignment as partners expressing different emotions concurrently. These configurations describe affective distributions within the dyad, irrespective of va-lence. Alignment does not imply effectiveness, and misalignment does not imply breakdown; both are relational affective states.

Building on this distinction, we organize collaborative emotion regulation with a 2×2 framework defined by (a) emotional configuration (aligned vs. misaligned) and (b) regulatory focus (parallel vs. joint) (Fig. 7). This yields four interactional configurations:

- Misaligned–Parallel: partners experience different emotions and regulate independently.
- Misaligned–Joint: partners recognize divergence and engage in interpersonal repair.
- Aligned–Parallel: partners share an emotion but regulate independently.
- Aligned–Joint: partners share and jointly transform their affective state.

Regulation is modeled as transitions among these configurations over time. In collaborative problem solving (CPS), two transition types are particularly salient: (1) *Misalignment-to-Alignment*, reflecting interpersonal repair toward a shared state; and (2) *Aligned-to-Aligned*, reflecting joint transformation from one shared emotion to another (e.g., confusion to engagement). This transition-based view conceptualizes regulation as a dynamic reorganization of affective configurations embedded in collaborative activity.

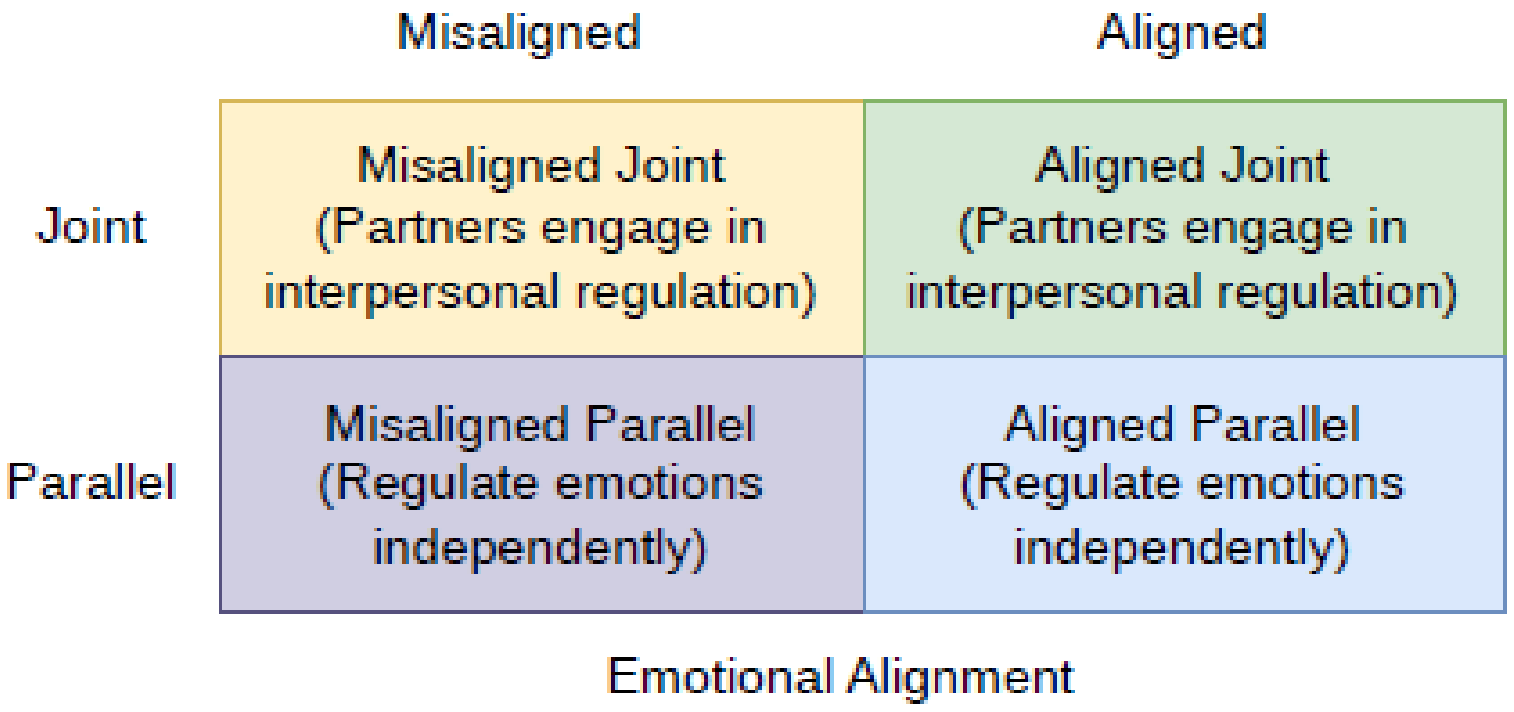

***Figure 7:** Collaborative emotion regulation framework organized as a 2×2 space defined by emotional configuration and regulatory focus.*

### 4.3.2 Study Context and Multimodal Data Collection

We conducted a two-month, IRB-approved classroom study with 10th-grade students at a public high school in the southeastern United States. Twenty-seven students, organized into 13 groups (12 dyads and one triad), used shared laptops to build computational models of one- and two-dimensional motion in the C2STEM environment. Following Stage 1 of our pipeline, we collected time-synchronized multimodal data from each group’s laptop: screen recordings, webcam video capturing facial expressions and posture, audio of group conversations, and C2STEM logs of the model-building process. In Stage 2, we developed a codebook to transcribe conversations. Two researchers iterated on the transcriptions, first establishing inter-rater reliability and then ensuring the transcripts were sufficiently accurate. Pre- and post-tests assessed students’ physics and computing knowledge. Groups without complete audio-video recordings for both problem-solving tasks were excluded, leaving six dyads for analysis. Each utterance was coded for the collaborative problem-solving (CPS) processes of information pooling and consensus building, with strong inter-rater reliability (Cohen’s $\kappa = 0.77$). These CPS codes define the task episodes used in the emotion analyses that follow.

### 4.3.3 Human-in-the-Loop Multimodal Emotion Recognition

We developed our human-in-the-loop approach to emotion recognition iteratively across studies. In earlier work, we built a human-in-the-loop multimodal pipeline to analyze student engagement in a collaborative learning environment [11]. Human experts developed a theory-based codebook that defined engagement through observable indicators in video and discourse (Stage 2). AI models used these definitions to classify engagement in classroom video segments (Stages 3 and 4). Experts then reviewed the model outputs and their justifications against the codebook, using the errors they identified to refine the models over successive cycles (Stage 5). Each refinement cycle measurably improved agreement between model outputs and human coding, demonstrating that the Human-AI loop improves the analytics themselves.

Figure 8 summarizes our general approach to a human-in-the-loop multimodal emotion recognition pipeline applicable to collaborative learning environments [65, 66]. The pipeline ingests aligned vision (video), speech, and text data. The speech stream includes both nonverbal cues (e.g., pitch, tone, and intonation) and transcribed verbal content treated as text. Each modality is processed independently to estimate continuous valence–arousal representations [113]. These unimodal estimates are treated as probabilistic signals of affect rather than ground-truth labels.

A first human validation stage follows the initial valence–arousal classification. In this stage, model outputs are audited for bias across contextual and demographic factors. When disparities are detected, bias mitigation procedures are applied, including targeted fine-tuning and validation independent of the student. This first loop improves robustness and fairness in unimodal settings before multimodal integration.

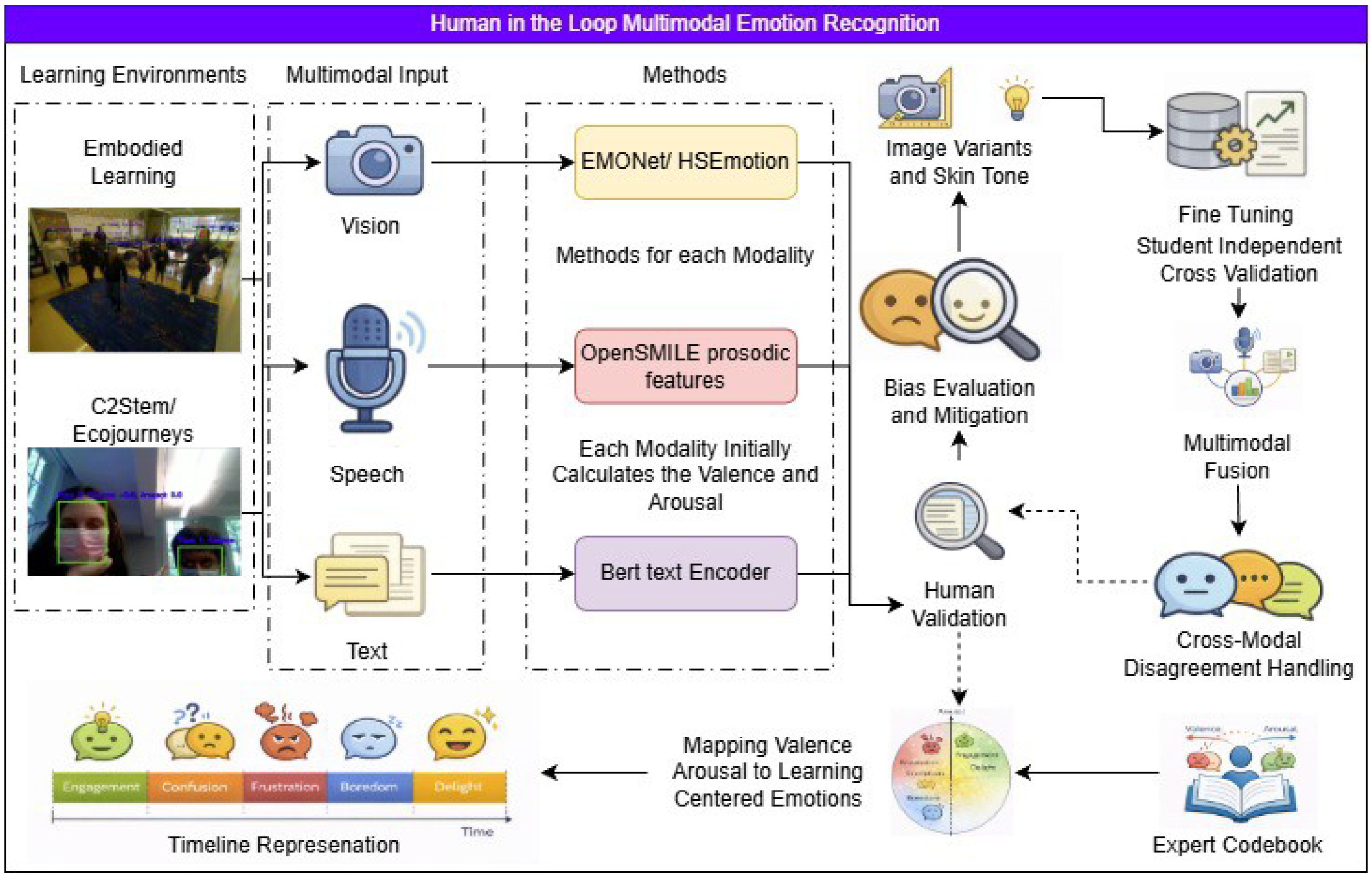

***Figure 8**: Human-in-the-loop multimodal emotion recognition pipeline*

After bias mitigation, multimodal fusion integrates predictions from vision, speech, and text. Cross-modal disagreements can arise when modalities yield inconsistent affective estimates within the same time interval. Rather than suppressing these inconsistencies through early fusion, the pipeline explicitly identifies disagreement intervals and routes them to a second human validation stage (illustrated by dotted arrows in Fig. 8). This second intervention differs from the first: whereas the first addresses systematic bias and the calibration of unimodal classifiers, the second focuses on resolving semantic inconsistencies across modalities during fusion and on adjudicating ambiguous segments.

Once disagreement intervals are reviewed and resolved, the validated valence–arousal time-lines are mapped to discrete learning-centered emotion categories. This mapping is guided by an expert codebook grounded in prior literature and domain expertise [2, 3]. Human involvement extends beyond auditing predictions; it also supports the conceptual linkage between continuous affective coordinates and theoretically meaningful learning-centered emotions. We apply the collaborative emotion regulation framework to data collected in the C2STEM environment (Section 4.4.3).

We modeled facial affect with EMONET and HSEmotion (ResNet backbones) trained for valence–arousal estimation and categorical facial expression recognition [51, 115, 145]. To better fit educational contexts, we fine-tuned the final layers on human-labeled classroom data. Vocal affect was computed from OpenSMILE prosodic feature sets (pitch contours, intensity, spectral descriptors, temporal variation) and classified using supervised learning [20]. Linguistic affect was inferred with a BERT-based transformer fine-tuned on educational discourse for contextual sentiment and emotion detection [1]. Predictions were generated at the utterance level when speech segments were available; otherwise, inference was performed at the frame level. We mapped continuous outputs from each modality to predefined learning-centered categories.

To ensure robustness in authentic classrooms, we assessed bias across lighting, camera angle, image resolution, and skin tone. Statistical analyses revealed significant performance disparities, consistent with context-dependent bias in facial emotion recognition. We mitigated these effects through a targeted Human-AI approach, including fine-tuning the final layers, student-independent cross-validation, and augmentation to improve invariance to illumination and pose, thereby narrowing gaps while preserving overall reliability [7, 8].

We also examined cross-modal disagreement by modeling face, speech, and text independently before fusion. Utterance-level polarity comparisons revealed divergences (e.g., facial neutrality paired with verbally expressed frustration, or prosodic tension absent from lexical content). We preserved these disagreement intervals and flagged them as potentially informative indicators of affective instability for subsequent regulation modeling.

Because automated predictions are uncertain, we incorporated human validation to calibrate emotion mappings and adjudicate ambiguous intervals. Independent reviewers inspected sampled segments, reconciled discrepancies through iterative discussion, and confirmed category labels and temporal boundaries, yielding high inter-rater agreement (Cohen’s $\kappa = 0.81$).

Finally, validated emotion timelines were synchronized within dyads to identify aligned and misaligned intervals, and these intervals were mapped onto CPS segments coded as Information Pooling (elicitation, externalization) and Consensus Building (conflict-oriented, integration-oriented, quick decisions). CPS segments define task episodes, whereas emotional intervals capture continuous affective configurations; transitions between intervals support temporal analyses of collaborative emotion regulation.

### 4.3.4 Study Results and Impact

**Emotional Distribution and Alignment:** Across 910 CPS segments from six dyads, emotional alignment was predominant (≈88%), with misalignment at ≈12%. Aligned episodes mainly involved shared engagement (≈57%) or shared confusion (≈24%), indicating that partners were often jointly focused or uncertain during model building. Misalignment most frequently occurred during Information Pooling, especially Externalization, when students verbalized their reasoning and revealed understanding gaps. Among misaligned pairs, Engagement–Confusion was most common (≈65 instances; ≈57%), followed by Engagement–Frustration and Confusion–Frustration; all others were under 2%.

**Temporal Regulation Pathways:** Two regulatory pathways were observed: (1) Misalignment-to-Alignment (Interpersonal Repair): about 90% of misaligned intervals shifted to shared engagement within the same task, often resolving confusion into engagement during elicitation and early explanation or reassurance; (2) Aligned-to-Aligned (Shared Transformation): about 10% involved emotion shifts, mainly confusion-to-engagement as students pooled their knowledge, averaging ≈5.0 minutes ($SD = 1.5$), with brief engagement-to-delight shifts (about ∼1.2 minutes) after successful resolution. Overall, 91% of transitions ended in shared engagement; only eight persisted in confusion, and none in frustration or boredom beyond five minutes. Transition duration varied by CPS phase ($H(4) = 15.67$, $p < .001$), with longer durations during integration than during conflict.

**Impact:** The study used multimodal analyses to show that emotion alignment and misalignment during dyadic collaboration are measurable, transient relational states, enabling analysis beyond individual emotion frequencies. Recognizing that regulatory episodes are transitory, the research linked affective dynamics to CPS phases—elicitation, externalization, conflict, and integration—and viewed emotion regulation as part of socially shared regulation rather than an external overlay. The alignment-and-transition model connects affective science and learning analytics by computationally modeling interpersonal affect, paving the way for scalable emotion-aware analytics in classrooms. These analyses were only possible because the Human-AI pipeline produced validated, dyad-level emotion timelines; the human-in-the-loop approach enhances detection and annotation, making the study of interpersonal emotion regulation reliable and interpretable.

### 4.3.5 Implications and Future Work

Multimodal evidence suggests that affect in collaborative learning should be conceptualized as a relational, dyadic process rather than an individual trait. Unlike traditional approaches that analyze emotions per person, the alignment framework treats the dyad as the unit of affective organization and preserves the relational structure and temporal continuity of affective signals. Transition patterns indicate phase-sensitive regulation: affective repair tends to occur during elicitation and knowledge externalization, whereas shared affect transformation emerges during knowledge integration. Accordingly, emotion-aware interventions should be synchronized with CPS demands, prioritizing support during clarification phases rather than during consolidation. By detecting sustained confusion or frustration, our analytics enable teachers and adaptive agents to intervene when clarification is most needed.

Methodologically, alignment can be derived from multimodal data. Future work should test its generalizability across domains and repeated tasks and use longitudinal designs to examine whether regulation becomes more efficient over time and whether alignment stability predicts resilience in complex problem solving, thereby positioning collaborative emotion regulation as a marker of collaborative expertise.

## 4.4 Copa: A Conversational Agent Supporting Student Learning

OELEs often shift learning tasks from selecting answers (e.g., multiple-choice) to constructing digital artifacts, such as computational models [66] and causal maps [80], to represent scientific processes. In these environments, understanding learning must be distributed across modalities. Model-building actions can surface cognitive processes (e.g., constructing, debugging, and assessing), while verbal explanations can indicate metacognitive processes (e.g., planning, reflecting, and monitoring) [126, 127]. Environment log traces clarify what students do, whereas collaborative discourse and agent interactions illuminate why they did it, what they believed, and how knowledge is constructed through dialogue and interaction—central tenets of social-cognitive and social-constructivist theories.

MMLA research shows that aligning complementary data streams yields richer insights than any single modality and can reveal patterns hidden when modalities are analyzed in isolation [29]. Copa applies this principle by combining two live sources of learner evidence: C2STEM activity logs and student–agent dialogue, while synchronized audio, video, and screen recordings provide additional evidence for post hoc human validation. Therefore, Copa represents the analytics-to-action component of the chapter’s MMLA account: multimodal evidence is not analyzed solely to describe learning but is converted into adaptive support for students in their learning tasks. Copa’s development and evaluation instantiate the five stages of the human–AI pipeline introduced in Section 3.

Stage 1 collects and aligns activity logs, dialogue, audio, video, and screen recordings. In Stage 2, teachers, students, curriculum experts, and learning scientists define the evidence, learning needs, agent role, and feedback principles that should guide the system [30, 34]. In Stage 3, specialized log-processing, assessment, and retrieval components transform live data into representations of student strategy, mastery, and knowledge needs. In Stage 4, these representations are integrated into a shared learner model and used to select an appropriate pedagogical policy and feedback move. Stage 5 combines quantitative evaluation with manual triangulation, student feedback, and educator interpretation to validate that Copa’s inferences and interventions remain grounded, useful, and pedagogically appropriate [31].

Building on this pipeline, we developed Copa (Collaborative Peer Agent), an LLM-based multimodal pedagogical agent embedded in C2STEM (Section 4.4.3) that provides adaptive, theory-driven support to student dyads as they build computational models of kinematics [31]. Copa operationalizes the Evidence–Decision–Feedback (EDF) intervention framework [31], drawing on Social Cognitive Theory (SCT; [13]), social constructivism, and the Zone of Proximal Development (ZPD; [137]). The human–AI MMLA pipeline and EDF serve different but complementary purposes: the former specifies how trustworthy learner evidence is collected, modeled, integrated, and validated, whereas EDF specifies how that evidence is converted into an interpretable pedagogical decision and feedback move.

### *4.4.1* Intervention Framework: Evidence–Decision–Feedback

EDF is not an alternative to the chapter-wide Human–AI MMLA framework. The Section 3 framework governs the construction and validation of the learner evidence used by Copa; EDF governs the subsequent conversion of that evidence into pedagogical action. Developed through participatory design with teachers, students, and learning scientists [30, 31, 34], EDF specifies three linked functions: Evidence, Decision, and Feedback, and treats in-terpretability as a cross-cutting requirement (Figure 9). Together, these functions answer four questions: What does the learner know? What does the learner need? How should the agent address that need? What evidence and policy justify the resulting feedback?

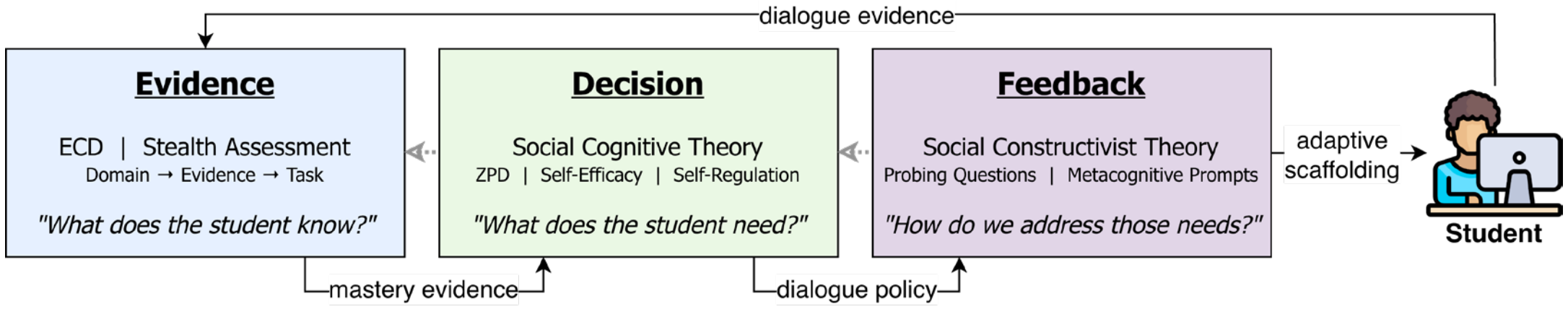

***Figure 9**: Evidence–Decision–Feedback (EDF) framework [31].*

**Evidence.** Drawing on Evidence-Centered Design (ECD) [93] and Stealth Assessment [125], EDF continuously and unobtrusively assesses *what students know*. It makes the agent’s evidentiary basis clear to stakeholders by having curriculum designers articulate a *domain model* (target knowledge), an *evidence model* (credible evidence), and a *task model* (activities that elicit evidence). As students progress, data from environment logs and agent interactions update a learner model that reflects their evolving mastery.

**Decision.** Explicit evidence modeling equips agents with tools for informed pedagogical decisions. EDF uses the learner model to identify student needs and guides pedagogical intent through a dialogue policy aligned with SCT, such as fostering self-efficacy and self-regulation, while operating within the ZPD. This policy shapes the agent's feedback to the student.

**Feedback.** The dialogue policy uses adaptive scaffolding with specific talk moves, such as probing for explanations and suggesting actions. Grounded in social constructivist principles, the Feedback module fosters dialogue that promotes explanation, meaning negotiation, and the co-construction of understanding rather than simply providing answers. Student responses help update the learner model, keeping an accurate representation of their knowledge.

**Interpretability.** EDF prioritizes interpretability in its design. Each feedback move is linked to a dialogue policy, which in turn connects to evidentiary inferences based on observable student data (the gray arrows in Figure 9). Chain-of-thought (CoT) prompting fosters structured reasoning, enabling feedback decisions to reference selected policies and evidence from raw log data. This traceability ensures that feedback is grounded in clear, theory-aligned reasoning and linked back to the original student input.

### 4.4.2 Agent Architecture

Copa is an agentic, multi-agent implementation of the EDF framework that operationalizes adaptive scaffolding through a modular architecture [31]. It comprises four specialized agents that operate semi-autonomously over a shared learner model with bounded autonomy [104]. Each agent can reason about learner evidence and propose actions, but its behavior is constrained by EDF’s ordered workflow and a limited dialogue-policy space. These constraints serve as pedagogical guardrails, preventing open-ended planning while enabling distributed reasoning that remains instructionally coherent (see Figure 10) [31].

Stage 2 of Copa’s development prioritized stakeholder expertise rather than treating the agent’s role and feedback policy as purely technical choices. Semi-structured case-study interviews with three students and two experienced STEM teachers produced twelve design principles for teaching and peer agents [30]. Both groups emphasized synthesizing multiple forms of learner evidence and scaffolding without simply revealing answers. Teachers also prioritized collaboration, generalizable learning goals, engagement, and class-level support, whereas students emphasized task-relevant assistance, agency over intervention timing, reassurance, and encouragement [30]. In a complementary teacher–researcher–AI study, an experienced high-school teacher reviewed an AI-generated multimodal timeline and distinguished the point at which students crossed a difficulty threshold from the later point at which intervention became appropriate [34]. The interval between these points informed Copa’s design by showing that immediate intervention can deprive students of opportunities to diagnose and resolve difficulties independently.

These stakeholder findings motivated a shift in Copa’s role from an authoritative tutor to a knowledgeable peer. Copa uses aligned environment logs and student–agent discourse to scaffold inquiry, explanation, exploration, and critical thinking while preserving student agency and reducing the risk of learned dependence associated with continuously available expert tutoring [30, 31].

Copa’s four agents implement the modality-processing and integration functions described in Stages 3 and 4 of the human–AI pipeline. The StrategyAgent processes C2STEM activity logs to identify the problem-solving strategy currently in use and produces an evidence statement grounded in the associated actions. The AssessmentAgent combines that strategy with the current model state and prior learner states to estimate conceptual mastery, identify gaps, and update the shared learner model. The KnowledgeAgent uses the learner state and log context to retrieve task- and domain-relevant information via log-contextualized retrieval-augmented generation (LC-RAG), producing evidence and domain knowledge aligned with the dyad’s immediate needs [33]. Finally, the DialogueAgent integrates the learner model, accumulated evidence, and domain knowledge, selects a bounded dialogue policy, and realizes that policy as a concrete talk move and a student-facing response [31].

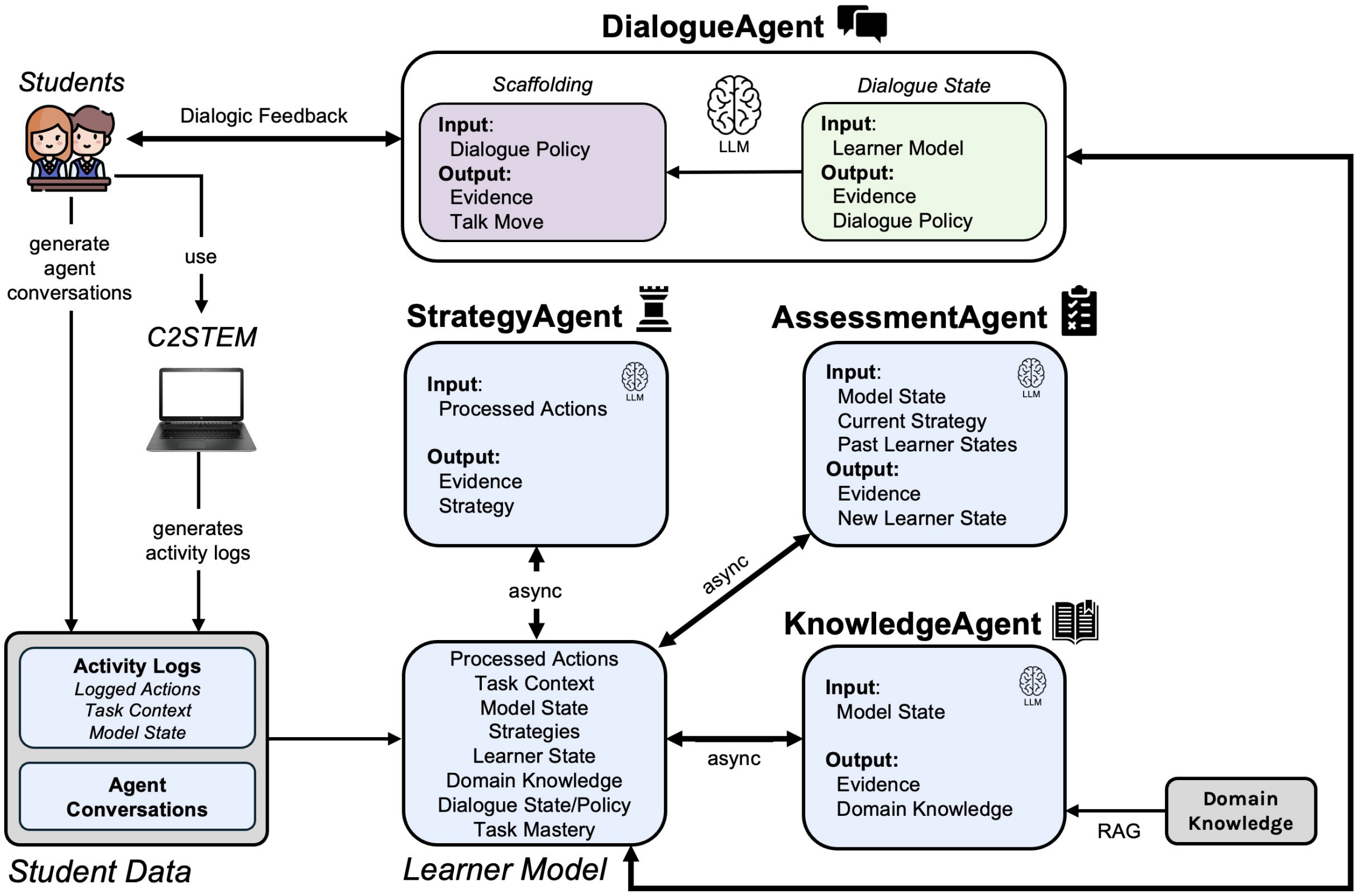

***Figure 10**: Copa’s four-agent architecture color-coded to EDF (Evidence, Decision, Feedback) [31].*

Thus, the three asynchronous evidence agents perform Stage 3 representation and inference, while the shared learner model and DialogueAgent perform Stage 4 integration and feedback generation. Each component produces a defined intermediate output—strategy evidence, assessment evidence, retrieved knowledge, or a policy-grounded response—rather than passing an opaque prompt directly to a general-purpose LLM. Module-level justifications preserve end-to-end traceability from the generated feedback, through the selected policy and learner-state inference, to the original log or dialogue evidence [31].

### 4.4.3 C2STEM Environment

Copa is integrated into C2STEM, a computer-based environment for STEM+C learning [34, 66]. Students create, run, and revise models to connect physics concepts, such as position and velocity, with computational concepts, such as variables and loops [31]. In the kinematics curriculum, C2STEM focuses on 1-D and 2-D motion, enabling student dyads to develop computational models that simulate the motion of objects, such as a truck (1-D) and a drone (2-D), using block-based code that supports multiple solution paths [31, 33]. The main goal is for students to develop and apply effective strategies to build working models while enhancing their conceptual understanding of the problem domains (physics and computing). Figure 11 illustrates the C2STEM environment with Copa.

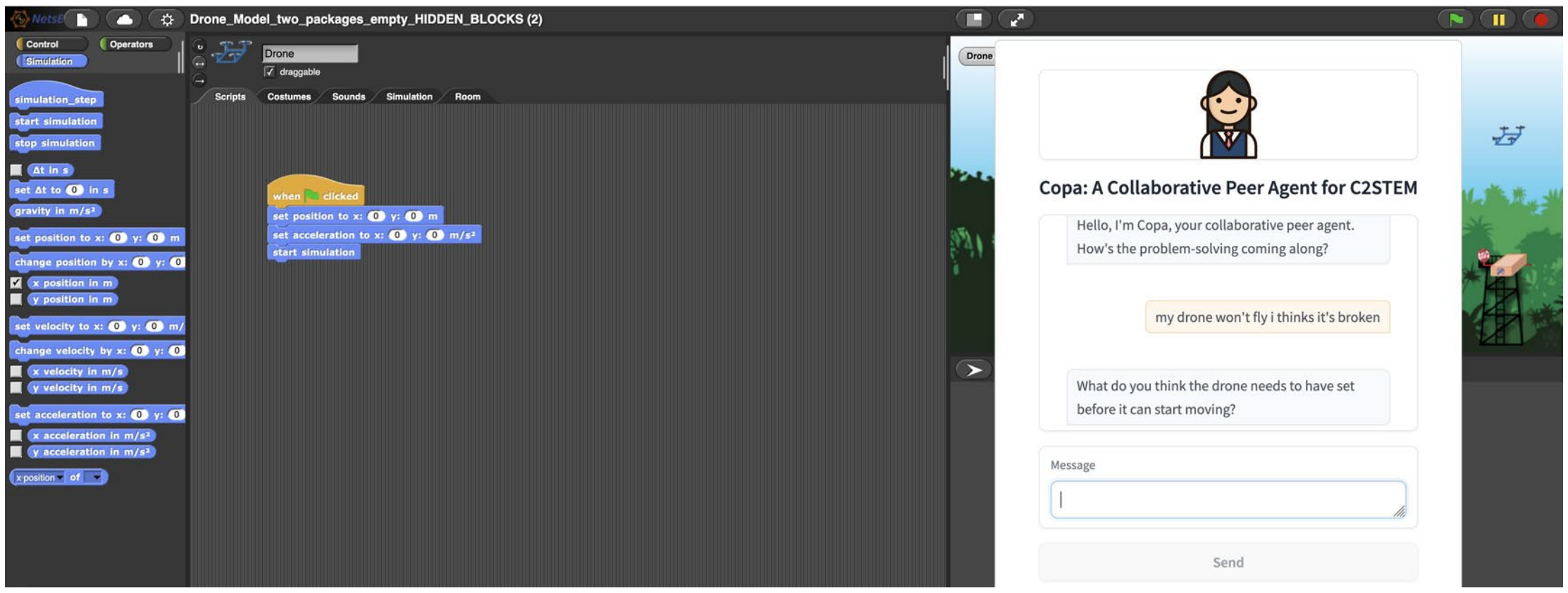

***Figure 11**: C2STEM environment and Copa [31].*

### 4.4.4 Experimental Studies

To instantiate Stage 5 of the human–AI pipeline, we evaluated Copa in an in situ high-school deployment, assessing whether its evidence, decisions, and feedback were adaptive, learning-relevant, interpretable, and acceptable to students and educators in an authentic setting [31]. In collaboration with five STEM educators and learning scientists, we deployed Copa in a southeastern U.S. high-school science classroom with $n = 33$ sophomore dyads (ages 15–16) participating in a six-week C2STEM kinematics curriculum (two-hour sessions, once weekly) [31]. Students were introduced to Copa five months earlier via a “short teaser” activity that clarified its pedagogical role (supporting sense-making rather than providing direct answers). They completed two warm-up tasks to acclimate; analyses focus on the three subsequent modeling tasks [31].

Across sessions, we collected 7,017 logged environment actions (mean ≈213 per dyad per session) and 238 student-agent conversation turns (mean ≈7 per dyad per session), along with Copa’s reasoning outputs (i.e., its chain-of-thought decision-making justifications)

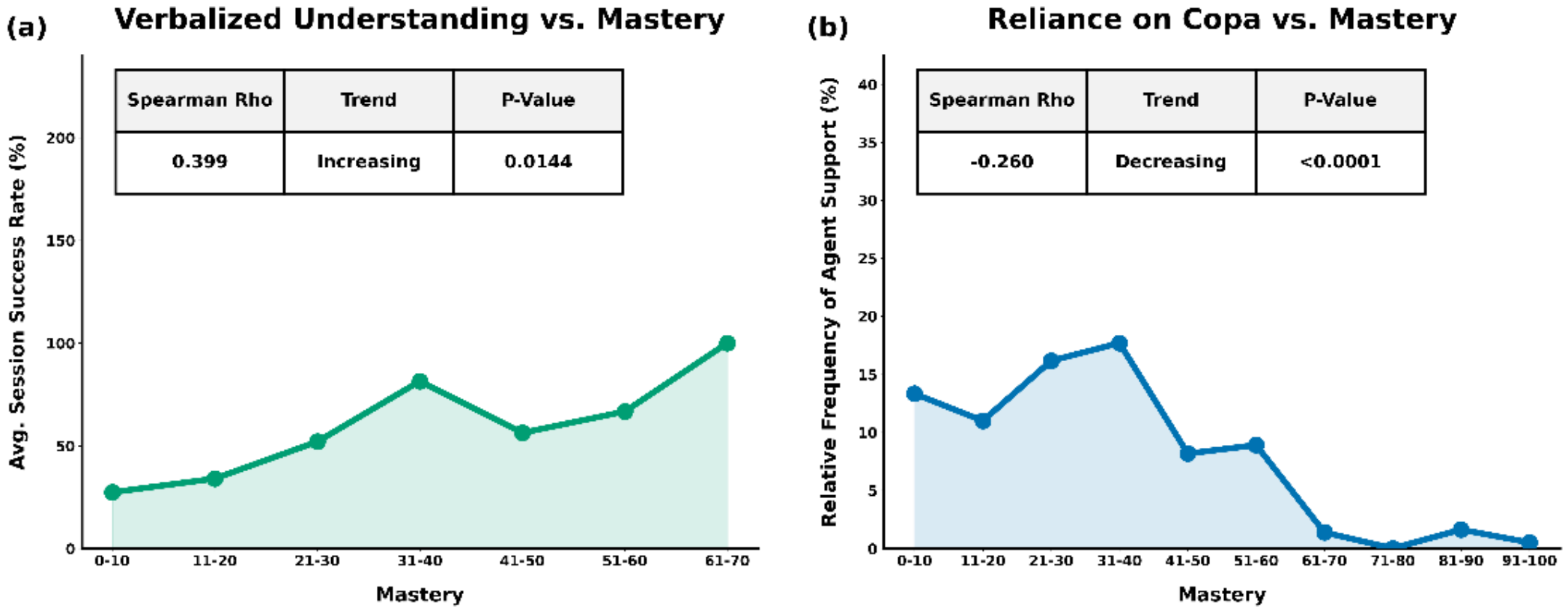

***Figure 12: (a)*** *Correlation between success rate and mastery deciles (RQ2).* ***(b)*** *Correlation between student requests for agent support and mastery deciles (RQ3).*

[31]. We conducted analyses at the dyad level and manually triangulated them using student audio, video, and screen recordings. Students also completed an anonymous semi-structured exit survey, and findings were discussed with participating educators for interpretive feedback [31].

We evaluate Copa by answering four questions.

**(1)** **Does scaffolding adapt as students make progress?** A core promise of EDF is personalized, context-aware feedback that adapts as students achieve task mastery [31]. This is critical in open-ended learning, where static help (i.e., “*one-size-fits-all*”) can under-support novices or become redundant for more proficient dyads. We analyzed how often EDF selected interaction strategies across task-mastery quintiles and tested monotonic trends using Spearman’s $\rho$ [31]. Consistent with EDF’s ZPD-driven design, Copa probed understanding less often as mastery increased, while increasing action-focused guidance and extension prompts. This pattern suggests a shift from diagnosis toward supporting forward progress as students improved [31]. Results are presented in Table 1.

| Dialogue Policy | Spearman’s $\rho$ | Trend | $p$-value |
|---|---|---|---|
| Probe Student Understanding | −0.34 | Decreasing | 0.034 |
| Suggest Concrete Environment Action | 0.33 | Increasing | 0.039 |
| Push Limit of Student Understanding | 0.42 | Increasing | 0.007 |

**Table 1.** Dialogue policy adaptation across task mastery quintiles.

**(2)** **Is task progress accompanied by demonstrated understanding?** Open-ended tasks can sometimes yield superficial success by enabling completion through trial and error rather than true understanding. Therefore, EDF distinguishes task mastery from demonstrated understanding, which reflects what students can articulate about their code and kinematics [31]. To assess the relationship between understanding and mastery, we calculated a response success rate, i.e., the proportion of instances in which students correctly explained their code after an agent probe, and correlated this rate with mastery deciles using Spearman’s $\rho$ [31]. Our findings indicated a significant positive relationship, showing that as dyads advanced, they articulated correct reasoning for their computational choices more frequently [31]. Results are shown in Figure 12(a).

**(3) Does reliance on the agent decrease as mastery increases?** A practical concern with LLM-based support is overreliance: students may defer to the agent rather than developing autonomy, potentially undermining self-efficacy and critical thinking. Although EDF aims to mitigate learned dependence by encouraging explanation and inquiry, this claim requires evidence from authentic use [31]. Because students could consult Copa at will, we tested whether voluntary help requests declined as students’ models improved. We computed the normalized proportion of Copa turns across mastery deciles and observed a significant negative relationship: dyads asked for support most often early on, then increasingly relied on their own reasoning (or their partner’s) as mastery increased [31]. Results are shown in Figure 12(b).

**(4) Is the agent’s feedback interpretable and traceable to evidence?** For classroom adoption, teachers and researchers must understand why the agent responded as it did. Interpretability is crucial to ensure that Copa uses intended evidence rather than generating plausible but ungrounded feedback [31]. We evaluated the three links in EDF’s reasoning chain: Grounding (student input data → extracted evidence), Alignment (evidence → decision), and Faithfulness (decision → generated feedback) [31]. Grounding was measured by keyword recall from logs to extract evidence, while Alignment and Faithfulness used SBERT-based semantic similarity with random permutation-test baselines [31]. All links showed statistically significant non-random structure, indicating that Copa’s feedback was systematically traceable to evidence and decisions [31].

| Trace Component | Metric | Actual | Random | p-value |
| --- | --- | --- | --- | --- |
| Grounding (Data → Evidence) | Keyword Recall | **0.43** | 0.21 | $p < 0.001$ |
| Alignment (Evidence → Decision) | SBERT Similarity | **0.64** | 0.39 | $p < 0.001$ |
| Faithfulness (Decision → Feedback) | SBERT Similarity | **0.48** | 0.24 | $p < 0.001$ |

**Table 2.** Interpretability results for all three links.

### *4.4.5* Stakeholder validation and acceptance.

Student exit-survey responses provided learner-centered validation of Copa’s pedagogical role. Students generally recognized that its questions promoted critical thinking, but ratings of Copa’s understanding and feedback utility were lower. Some students expected immediate solutions and interpreted delayed or repeated scaffolding as system failure, describing Copa as “broken.” Educators similarly observed frustration when students ignored guidance and triggered repeated feedback loops. However, they also described those exchanges as comparatively “human” and recommended explaining Copa’s evidence-based scaffolding strategy at the beginning of the curriculum to establish appropriate expectations and trust [31]. These findings expose a design constraint that performance metrics alone would miss: a theoretically appropriate intervention can fail to support learning if students do not understand or accept its pedagogical purpose. In the iterative human–AI pipeline, this stakeholder feedback therefore informs revisions to onboarding, dialogue policy, feedback timing, and the evidence used to estimate when intervention is warranted.

### *4.4.6* Implications and Future Work

Copa demonstrates how MMLA can support learning by converting evolving learner evidence into specific pedagogical actions. Early in a task, Copa probes students’ explanations to elicit and assess conceptual understanding; as mastery increases, it shifts toward action-oriented guidance and extension prompts; and it gradually fades support as dyads become more able to proceed independently [31]. The positive relationship between mastery and successful explanations indicates that task progress was accompanied by increasingly articulated understanding, while the decline in voluntary help requests provides evidence that support did not produce increasing dependence. These process-level indicators suggest that Copa’s scaffolding was learning-relevant and autonomy-supportive; because the deployment did not include a randomized no-agent comparison, they should not be interpreted as causal evidence that Copa increased learning outcomes. The study nevertheless closes the MMLA loop by demonstrating how validated multimodal evidence can guide adaptive support during learning rather than remaining solely a retrospective analytic output.

Future work will expand Copa’s concept of context beyond cognitive evidence to include a teacher-like perspective on problem-solving and collaboration. We plan to integrate multimodal indicators of (1) social regulation, (2) collaborative discourse, (3) metacognitive processes, and (4) affect and engagement to enhance existing mastery signals [126, 127]. This approach will enable the learner model to assess collaboration and regulation, allowing Copa to determine not only what to say but also when, to whom, and in what collaborative context.

# 5 DISCUSSION, OPEN CHALLENGES, AND THE FUTURE

The studies in this chapter illustrate an end-to-end progression in multimodal learning analytics for ecologically valid classrooms. SyncFlow provides open-source, classroom-oriented infrastructure for capturing, synchronizing, storing, and processing heterogeneous data streams at scale; the embodied-learning study demonstrates theory-aligned inference of SRL and SSRL behaviors, supplemented by scalable LLM-based verification; the emotion-regulation study extends the framework to relational and socio-affective processes; and Copa transforms evolving learner evidence into adaptive, evidence-traceable support. Collectively, these contributions move beyond isolated multimodal classifiers toward an integrated account of how classroom activity can be captured, interpreted, validated, and used to support learning.

## 5.1 MMLA as an End-to-End Inferential Process

A central implication of this work is that the validity of MMLA cannot be pinned to any single modality or pipeline stage. Rather, it is an end-to-end property of the inferential chain linking classroom activity, captured signals, modality-specific representations, educational constructs, and pedagogical decisions. Accurate synchronization does not, by itself, guarantee meaningful measurement; accurate unimodal models do not necessarily yield valid educational constructs; and valid retrospective analytics do not necessarily justify an intervention. An MMLA system is, therefore, only as trustworthy as the weakest link in this chain.

This perspective broadens the conventional view of MMLA as a technical problem of combining modalities. Data capture, representation, fusion, validation, and intervention are interdependent components of a larger measurement system. For example, errors in speaker attribution can affect the identification of collaborative behaviors, and temporal misalignment can alter the inferred relationship between an emotional response and the event that produced it. Similarly, constructs such as Planning or Reflecting may be theoretically meaningful yet difficult to distinguish from adjacent behaviors within short observation windows. These dependencies make provenance and interpretability essential: researchers should be able to trace a higher-level inference back to the modality-specific evidence and decision criteria that produced it.

In addition, late fusion offers more than a technical mechanism for combining data streams. By preserving contributions from speech, video, movement, and log evidence, late fusion supports error diagnosis, cross-modal comparison, and human review. In authentic classrooms, disagreement among modalities should not automatically be treated as noise to be eliminated. For example, a neutral facial expression accompanied by frustrated language or vocal tension may be a consequential feature of the learning interaction rather than a modeling failure. Preserving such discrepancies can support both scientific interpretation and more context-sensitive models of learning.

The studies also clarify the role of theory in MMLA. Learning theory should do more than motivate variable selection at the start of a study. It should guide construct definitions, specify observable indicators, inform the temporal scale of analysis, constrain model interpretations, and shape feedback decisions. In the embodied-learning study, SRL and SSRL theory informed the codebook used to distinguish Planning, Enacting, Monitoring, Reflecting, and Interacting. In the emotion-regulation study, a relational framework shifted the unit of analysis from the individual student to the dyad and represented regulation as transitions among affective configurations. With Copa, the Evidence–Decision–Feedback framework constrained how learner evidence was converted into pedagogical action. Across the studies, theory functioned as part of the analytic architecture rather than merely providing background justification.

## 5.2 Human–AI Collaboration Across the MMLA Pipeline

The results further suggest that Human–AI collaboration should be understood as an iterative division of labor rather than a final human check on automated outputs. Learning scientists and educators provide theoretical grounding, construct definition, contextual interpretation, and judgments about pedagogical relevance. AI methods provide computational scale, consistency, rapid retrieval, and the ability to identify candidate episodes across data volumes that would be impractical to inspect manually. Neither contribution is sufficient on its own.

Human involvement is especially important when constructs overlap, evidence is incomplete, or the consequences of an inference are substantial. In the embodied-learning study, experts identified ambiguity between Planning and Reflecting and corrected errors stemming from overlapping speech and attribution. In the emotion-regulation pipeline, human review supported the calibration of emotion mappings, the assessment of contextual and demographic bias, and the adjudication of cross-modal disagreement. In the Copa study, feedback from students and educators showed that theoretically appropriate scaffolding could still be perceived as repetitive or unhelpful when learners did not understand the agent’s pedagogical purpose. These cases demonstrate that validity includes contextual and stakeholder judgment alongside model performance.

At the same time, relying on comprehensive expert review would recreate the scalability problem that MMLA is intended to address. The LLM-as-Judge study offers one approach to this tension by using AI for triage and consistency checking while retaining human oversight. However, an automated judge should not be treated as an independent source of ground truth. Its judgments depend on the codebook, prompt policy, evidence representation, and the quality of the human-validated examples used to evaluate it. Its most appropriate role is therefore to prioritize uncertain or inconsistent cases, identify potential errors, and expand the coverage of quality assurance—not to eliminate expert adjudication.

The productive division of labor should vary with uncertainty and consequences. Automation should be emphasized when evidence is strong, criteria are stable, and errors have limited pedagogical consequences. Ambiguous, novel, or high-impact cases should be surfaced for human examination. Future MMLA systems should support this division explicitly through calibrated uncertainty estimates, abstention mechanisms, evidence provenance, and escalation rules that specify when an automated inference requires review.

## 5.3 From Analytics to Pedagogical Action

An additional contribution of this chapter is the progression from retrospective analytics to adaptive support. Much MMLA research focuses on describing learning processes after an activity has ended. Copa demonstrates how learner evidence can instead inform support during learning. This transition raises the evidentiary bar. A retrospective analytic system and a real-time intervention system should not be evaluated by the same criteria because an intervention can redirect attention, interrupt productive struggle, influence collaboration, or create dependence on automated assistance.

Evidence traceability is necessary but not sufficient for effective intervention. A response may be grounded in learner activity and faithfully generated by a selected dialogue policy yet arrive at an inappropriate moment or fail to address the dyad’s current needs. Intervention quality depends on at least four questions: whether the underlying learner-state inference is valid, whether intervention is warranted, whether the selected pedagogical strategy is appropriate, and whether students understand and accept the support.

The Copa findings provide initial evidence relevant to these questions. Its dialogue strategy shifted as task mastery increased; students’ successful explanations were positively related to mastery; and voluntary requests for support declined as students progressed. These findings are consistent with adaptive, autonomy-supportive scaffolding. Student and educator feedback also indicated that acceptance depended on expectations, feedback timing, and the transparency of Copa’s role. These results reinforce the importance of including stakeholder acceptance and classroom integration in the evaluation of MMLA-based interventions.

The emotion-regulation findings introduce an additional consideration for future interventions: the temporal and relational context of support. Emotional alignment was common in the analyzed dyads, but it should not be assumed to be productive, nor should misalignment be taken as failure. Shared confusion may signal an opportunity for joint sense-making, while temporary misalignment may arise when one partner introduces a new perspective. Emotion-aware systems should therefore respond to the persistence, transitions, and task context of affective states rather than reacting to isolated emotion labels. In collaborative settings, an agent must determine not only what to say but also when to intervene, which partner to address, and whether support should target cognitive, metacognitive, social, or affective processes.

## 5.4 Limitations and Boundary Conditions

In a recent editorial for the Journal of Learning and Instruction’s special issue on *Implementing Multimodal Learning Analytics in Ecological Settings*, Schneider et al. [118] note that AI-enabled MMLA has struggled to move beyond correlational descriptions toward demonstrable practical impact in real-world settings. Establishing causal relationships from noisy, high-dimensional multimodal data is complicated by small samples, potential overfitting, confounding factors, and ethical constraints on classroom experimentation. Schneider et al. also identify ongoing challenges in ensuring the validity, fairness, and lack of bias in mappings from low-level multimodal signals to higher-level learning constructs. These conditions make it especially important to distinguish among technical feasibility, measurement validity, and causal evidence of educational effectiveness.

The findings in this chapter should be interpreted within these boundaries. The studies collectively demonstrate feasibility across infrastructure, construct modeling, scalable verification, socio-affective analysis, and adaptive support, but they do not yet establish broad generalizability or causal effects on learning.

The embodied-learning analysis examined approximately 40 minutes of data from two enactments involving four fully consented students. Its primary contribution is the feasibility and interpretability of the late-fusion pipeline rather than population-level conclusions about SRL and SSRL. The LLM-as-Judge results are promising, including strong agreement with experts reported in the audit, but performance remained sensitive to prompt framing, decision thresholds, temporal alignment, and the structure of the multimodal feature summaries. Agreement between an automated judge and human reviewers does not, by itself, establish the validity of the underlying construct.

The emotion-regulation findings were based on six dyads with complete multimodal records. The identified transition patterns provide a useful foundation for studying collaborative affect, but they require replication across learning domains, age groups, group compositions, and repeated tasks. In particular, the predominance of alignment and transitions toward engagement may reflect characteristics of the activity, population, coding framework, or sample. Longitudinal studies are needed to determine whether the efficiency and stability of emotion regulation predict collaboration quality, resilience, or learning outcomes.

The Copa deployment involved 33 dyads within an authentic high-school curriculum, yielding valuable ecological evidence. However, the lack of a randomized comparison condition limits causal interpretation. The observed relationships among mastery, explanation success, scaffolding strategy, and help-seeking indicate process-level associations rather than evidence that Copa produced learning gains. Future evaluations should separate the accuracy and traceability of the agent’s reasoning from the effects of its interventions on conceptual understanding, collaboration, transfer, and learner autonomy.

SyncFlow demonstrates that synchronized collection and near-real-time processing are feasible at the classroom scale, including a deployment with approximately 70–90 concurrent streams. Further evaluation is needed across schools with varying network conditions, devices, physical layouts, technical staffing, and data-governance requirements. Operational metrics should include data loss, synchronization errors, modality-specific missingness, processing latency, recovery from device disconnection, and the human effort required to configure and maintain a deployment.

## 5.5 Open Challenges and Research Agenda

Several cross-cutting tensions will shape the next phase of MMLA research. The first is the tension between scale and construct validity. Automation can expand analytic coverage, but it may also reproduce ambiguous codebook definitions or allow constructs to drift across contexts. Cross-site studies should therefore examine whether construct definitions, model thresholds, and evidence mappings remain stable across demographic groups, instructional settings, and learning tasks. Evaluation should include measurement invariance, subgroup performance, and systematic bias audits, in addition to aggregate predictive accuracy.

A second tension concerns temporal precision and interpretability. Fine-grained models can capture rapid changes in behavior and affect, but predictions at very short intervals may be unstable or educationally meaningless. The appropriate temporal unit should be derived from the learning process under study rather than from the sampling rate of available sensors. Future research should compare event-, utterance-, episode-, and session-level representations and examine how temporal context influences construct identification and intervention decisions.

Third, MMLA must address robustness in realistic classroom conditions. Benchmarking should report performance under occlusion, overlapping speech, missing modalities, device failure, reconnection, and distribution shift. Systems should degrade gracefully when a modality is unavailable, rather than silently drawing conclusions from incomplete evidence. Reporting uncertainty and each modality's contribution would help researchers and educators determine when an inference remains usable.

Practical deployment must also address the storage and computational demands of large volumes of audio, video, and interaction data, as well as the infrastructure needed for reliable, low-latency processing. Automated data capture does not eliminate the need for resource management, system monitoring, and recovery procedures. Future platforms should therefore support scalable provisioning, automated quality checks, and clear reporting of data loss or processing failures while minimizing the need for continuous on-site technical oversight.

Fourth, stronger study designs are needed to determine whether MMLA-informed interventions improve learning. Larger, more diverse samples are important, but sample size alone will not establish causality. Randomized, quasi-experimental, longitudinal, and micro-randomized designs can test whether support delivered at specific times improves conceptual understanding, collaboration, transfer, and autonomy. Such evaluations should combine outcome measures with process evidence that explains how and why an intervention produced, or failed to produce, an effect.

Fifth, adoption depends on alignment with classroom practices and stakeholder expectations. An analytic system may be technically accurate yet ineffective if its outputs are difficult to interpret, arrive at inconvenient times, conflict with teacher priorities, or are rejected by learners. Educators should, therefore, participate in defining constructs, selecting actionable indicators, determining feedback timing, and establishing procedures for overriding or contesting automated recommendations. Students should also receive clear explanations of an agent’s role, the evidence it uses, and why it may provide scaffolding rather than direct answers.

Finally, privacy, fairness, and governance must be treated as design requirements rather than post hoc constraints. Multimodal classroom data may reveal identity, emotion, peer relationships, and behavior beyond what is necessary for a particular educational purpose. Responsible systems should prioritize data minimization, clearly defined access and retention policies, meaningful consent and assent, secure processing, and procedures that allow students and educators to inspect or contest analytic conclusions. Fairness audits should consider not only demographic performance disparities but also differences in classroom participation, language use, communication style, camera visibility, and access to reliable technology. Trust depends on both model transparency and clarity about who controls the data and who is authorized to act on the resulting inferences.

Addressing these challenges will require coordinated efforts among learning scientists, AI researchers, technology developers, educators, students, administrators, and other educa-tional stakeholders. Collaboration across these groups is essential to ensure that technical advances remain theoretically meaningful, operationally feasible, pedagogically useful, and responsive to the needs and constraints of authentic learning environments.

## 5.6 Conclusion

The promise of MMLA in open-ended learning environments lies not merely in capturing more classroom data. It lies in building defensible connections among multimodal evidence, theories of learning, and actions that educators and learners recognize as appropriate. SyncFlow, the human–AI construct-modeling pipeline, the emotion-regulation framework, and Copa illustrate successive components of this progression—from synchronized capture to interpretable analysis, scalable validation, and adaptive support.

The field’s next challenge is to determine when these connections generalize, when they improve learning, and when an MMLA system should defer to human judgment. Addressing this challenge will require technical reliability, theoretical discipline, causal evaluation, stakeholder participation, and accountable governance in equal measure. If these requirements are met, MMLA can progress from producing increasingly rich descriptions of classroom activity to providing trustworthy, educationally meaningful support for learners and educators in authentic learning environments.

# ACKNOWLEDGMENTS

This research has received partial funding from the NSF AI Institute Engage AI (grant number DRL-2112635) and the IES Gen AI for STEM Education GENIUS Center (grant number R305C240010). The authors declare that there are no known conflicts of interest. Any opinions, findings, conclusions, or recommendations expressed in this chapter are those of the authors and do not necessarily represent the views of our sponsors.